\documentclass[twocolumn,reprint,aps,prd,floatfix,superscriptaddress,showpacs,nofootinbib,notitlepage,preprintnumbers]{revtex4-2}

\usepackage{amsmath}
\usepackage{amsfonts}
\usepackage{bm}
\usepackage{bbm}
\usepackage{braket}
\usepackage{graphicx}
\usepackage[dvipsnames]{xcolor}
\usepackage{booktabs}
\usepackage{adjustbox}
\usepackage{placeins}
\usepackage{algorithm}
\usepackage{algpseudocode}
\usepackage{tikz}
\usepackage{hyperref}
\usetikzlibrary{quantikz2}

\makeatletter
\newenvironment{appendixfigure}
  {\par\medskip\noindent\begin{minipage}{\linewidth}\def\@captype{figure}\centering}
  {\end{minipage}\par\medskip}
\makeatother

\newcommand{\defeq}{\ \dot{=} \ }
\newcommand{\abs}[1]{\left\lvert#1\right\rvert}
\newcommand{\tr}[2][]{\mathrm{tr}_{#1}\left(#2\right)}
\renewcommand{\mod}[1]{\,\left(\operatorname{mod}\,#1\right)}

\newcommand{\R}{\mathbb R}
\newcommand{\C}{\mathbb C}
\renewcommand{\H}{\mathcal{H}}
\renewcommand{\O}{\hat O}
\newcommand{\I}{\hat I}
\newcommand{\U}{\hat U}

\renewcommand{\P}[1][]{\ifx\\#1\\\mathbb P\else\mathbb P\left(#1\right)\fi}
\newcommand{\E}[1][]{\mathbb{E}\left[#1\right]}
\newcommand{\Edef}[2][]{\ifx\\#1\\\mathbb E_{#2}\else\mathbb E_{#2}\left[#1\right]\fi}
\newcommand{\Ind}{\mathbbm{1}}
\newcommand{\Normal}[1]{\mathcal{N}\left(#1\right)}

\begin{document}

\title{Coherent covariance-scaled quantum random walks on an adaptive mesh}

\author{Amelia Fargason}
\email{afargason3@gatech.edu}

\author{Rasmit Devkota}
\email{rdevkota3@gatech.edu}

\affiliation{School of Physics, Georgia Institute of Technology, Atlanta, Georgia 30332, USA}
\affiliation{School of Mathematics, Georgia Institute of Technology, Atlanta, Georgia 30332, USA}

\date{\today}

\begin{abstract}
    Markov chain Monte Carlo (MCMC) methods are widely used to estimate quantities which are difficult or even impossible to measure directly. These methods all rely on random walks to explore a solution space. However, finding a close estimate to the solution presents convergence and stability difficulties. Recent work on classical MCMC methods has shown that scaling the steps of the random walks by the covariance of past samples can achieve better convergence rates in certain scenarios. While quantum MCMC methods have also been demonstrated with the goal of accelerating runtime, these covariance-scaled step generation methods have not been adapted to run efficiently on quantum processors. We propose two coherent methods for generating random walk steps based on the pair difference identity, whose normalized sums converge to a Gaussian with the desired covariance without computing and storing the full covariance matrix. We supplement these with a coherent adaptive mesh refinement (AMR) scheme which selects branch-dependent refinements from the known step basis vectors and register bounds.
    Through a variety of tests, we find the coherent step generation methods with AMR have lower next-step covariance error than the selected classical-resource-based baselines with AMR. We also show that AMR improves performance on data geometries that are poorly resolved by a fixed local mesh. These methods are a step towards efficient fully-quantum MCMC algorithms which may benefit a variety of applications.
\end{abstract}

\maketitle

{\def\thefootnote{}
\footnotetext{Both authors contributed equally to this work.}}

\section{Introduction}
\begin{figure*}[t]
    \centering
    \input{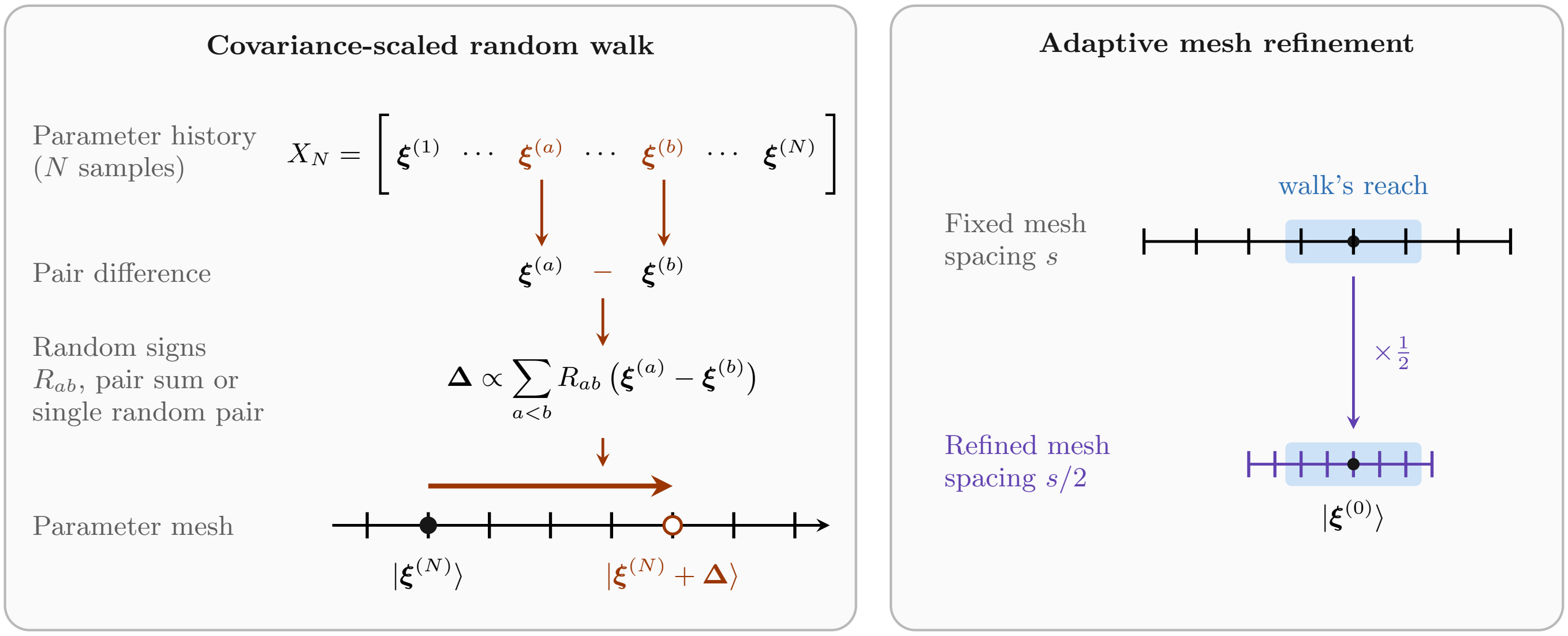}%
\begin{qvfit}
\definecolor{qvReach}{HTML}{378ADD}%
\begin{tikzpicture}[>=stealth]
  \tikzset{
    qv panel/.style={draw=qvInk!30,line width=0.8pt,rounded corners=8pt,fill=qvInk!2},
    qv panel title/.style={font=\bfseries,text=qvInk},
    qv note/.style={font=\small,text=qvInk!70,align=flush left,text width=2.7cm,anchor=west},
    qv pick/.style={qvRust,line width=0.9pt,->},
    qv step arrow/.style={qvRust,line width=1.6pt,-{Stealth[length=7pt,width=7pt]}}
  }

  \draw[qv panel] (-0.45,-1.15) rectangle (9.3,6.0);
  \node[qv panel title] at (4.425,5.55) {Covariance-scaled random walk};

  \node[qv note] at (-0.25,4.3) {Parameter history ($N$ samples)};
  \node[anchor=east] at (3.75,4.3) {$X_N=$};
  \draw[line width=0.8pt] (3.95,4.75) -- (3.85,4.75) -- (3.85,3.85) -- (3.95,3.85);
  \draw[line width=0.8pt] (8.95,4.75) -- (9.05,4.75) -- (9.05,3.85) -- (8.95,3.85);
  \node at (4.3,4.3) {$\bm\xi^{(1)}$};
  \node at (5.0,4.3) {$\cdots$};
  \node[text=qvRust] (a) at (5.7,4.3) {$\bm\xi^{(a)}$};
  \node at (6.4,4.3) {$\cdots$};
  \node[text=qvRust] (b) at (7.1,4.3) {$\bm\xi^{(b)}$};
  \node at (7.8,4.3) {$\cdots$};
  \node at (8.55,4.3) {$\bm\xi^{(N)}$};

  \node[qv note] at (-0.25,2.95) {Pair difference};
  \node (da) at (5.7,2.95) {$\bm\xi^{(a)}$};
  \node[text=qvRust] at (6.4,2.95) {$-$};
  \node (db) at (7.1,2.95) {$\bm\xi^{(b)}$};
  \draw[qv pick] (a.south) -- (da.north);
  \draw[qv pick] (b.south) -- (db.north);

  \node[qv note] at (-0.25,1.7) {Random signs $R_{ab}$, pair sum or single random pair};
  \node (step) at (6.4,1.6) {$\bm\Delta\propto\displaystyle\sum_{a<b}R_{ab}\,\bigl(\bm\xi^{(a)}-\bm\xi^{(b)}\bigr)$};
  \draw[qv pick] (6.4,2.65) -- (6.4,2.1);

  \node[qv note] at (-0.25,0.05) {Parameter mesh};
  \draw[qv pick] (6.4,1.05) -- (6.4,0.72);
  \draw[line width=0.9pt,->] (3.3,0.05) -- (9.0,0.05);
  \foreach \x in {3.7,4.4,5.1,5.8,6.5,7.2,7.9,8.6}{
    \draw[line width=1pt] (\x,-0.1) -- (\x,0.2);
  }
  \draw[qv step arrow] (4.4,0.5) -- (7.2,0.5);
  \fill[qvInk] (4.4,0.05) circle (0.1);
  \draw[qvRust,line width=1pt,fill=white] (7.2,0.05) circle (0.1);
  \node[below=3pt,font=\small] at (4.4,-0.1) {$\ket{\bm\xi^{(N)}}$};
  \node[below=3pt,font=\small,text=qvRust] at (7.2,-0.1) {$\ket{\bm\xi^{(N)}+\bm\Delta}$};

  \draw[qv panel] (9.7,-1.15) rectangle (17.4,6.0);
  \node[qv panel title] at (13.55,5.55) {Adaptive mesh refinement};

  \def\qvMid{15.0}\def\qvFixedY{3.3}\def\qvRefinedY{0.75}

  \fill[qvReach!25,rounded corners=2pt] ({\qvMid-0.78},{\qvFixedY-0.25}) rectangle ({\qvMid+0.78},{\qvFixedY+0.25});
  \fill[qvReach!25,rounded corners=2pt] ({\qvMid-0.78},{\qvRefinedY-0.25}) rectangle ({\qvMid+0.78},{\qvRefinedY+0.25});
  \node[font=\small,text=qvReach!80!black] at (\qvMid,{\qvFixedY+0.65}) {walk's reach};

  \node[qv note,text width=1.9cm] at (10.2,\qvFixedY) {Fixed mesh\\spacing $s$};
  \draw[line width=0.9pt] ({\qvMid-2.4},\qvFixedY) -- ({\qvMid+1.8},\qvFixedY);
  \fill[qvInk] (\qvMid,\qvFixedY) circle (0.07);
  \foreach \p in {0,...,7}{
    \draw[line width=1pt] ({\qvMid+(\p-4)*0.6},{\qvFixedY-0.15}) -- ({\qvMid+(\p-4)*0.6},{\qvFixedY+0.15});
  }

  \draw[qvIndigo,line width=0.9pt,->] (\qvMid,{\qvFixedY-0.4}) -- (\qvMid,{\qvRefinedY+0.4});
  \node[font=\small,text=qvIndigo,anchor=west] at ({\qvMid+0.1},{(\qvFixedY+\qvRefinedY)/2}) {$\times\tfrac12$};

  \node[qv note,text width=1.9cm,text=qvIndigo] at (10.2,\qvRefinedY) {Refined mesh\\spacing $s/2$};
  \draw[qvIndigo,line width=0.9pt] ({\qvMid-1.2},\qvRefinedY) -- ({\qvMid+0.9},\qvRefinedY);
  \foreach \p in {0,...,7}{
    \draw[qvIndigo,line width=1pt] ({\qvMid+(\p-4)*0.3},{\qvRefinedY-0.15}) -- ({\qvMid+(\p-4)*0.3},{\qvRefinedY+0.15});
  }
  \fill[qvInk] (\qvMid,\qvRefinedY) circle (0.07);
  \node[below=4pt,font=\small] at (\qvMid,{\qvRefinedY-0.15}) {$\ket{\bm\xi^{(0)}}$};
\end{tikzpicture}
\end{qvfit}%
    \caption{A summary of the methods proposed in this work for generating covariance-scaled quantum random walks. (Left) For each step of the random walk, we pair sample parameter vectors $\bm\xi^{(a)}$ and $\bm\xi^{(b)}$ from the full history $X_N$, compute their differences, and multiply by a random sign. For our pair sum method, we sum over all pair differences; for our single random pair method, we only use a single random pair. After renormalization, this gives a single substep $\bm\Delta$, which may not necessarily have the desired distribution. Over many such steps $\bm\Delta$, however, the accumulated step distribution approaches the desired Gaussian with covariance proportional to that of the history plus a regularizer, $\nu I_d + \gamma^2 \widehat\Sigma_N$. On a quantum computer, this corresponds to modular addition of parameter values encoded in multi-qubit states. (Right) Before each step of the walk, we choose for each group of histories the finest mesh spacing on which every history and every point the next step can reach still fit. The mesh keeps the same number of points and stays centered on the initial parameter vector $\bm\xi^{(0)}$, so the resolution increases around it without adding qubits to label regions which are anyway not explored. This method comes with its own overhead: a small counter register and repeated additions controlled on it.}
    \label{fig:summary}
\end{figure*}

Many quantities of interest in gravitational-wave inference \cite{cornish2015bayeswave,becsy2017parameter} and statistical mechanics \cite{Wolff1989} require calculations over high-dimensional probability distributions. These calculations can become expensive even when the underlying physical model is known. For example, we often want to find $P(A|B)$, the probability of $A$ given some data $B$, also known as the posterior. To obtain such a quantity, one requires the use of Bayes' theorem:
\begin{align}
    P(A|B) = \frac{P(B|A)P(A)}{P(B)}.
    \label{eq:bayes_theorem}
\end{align}
However, $P(B)$, the marginal likelihood, requires an integral over the parameter space that may be expensive to evaluate. Markov chain Monte Carlo (MCMC) methods allow sampling from a target density known only up to this normalizing constant \cite{Metropolis1953,Hastings1970}. Here, $P(B|A)$ is the likelihood and $P(A)$ is the prior. Their product gives the unnormalized posterior, and the common normalizing constant cancels in the Metropolis--Hastings acceptance ratio \cite{Hastings1970}. One constructs a Markov chain whose states are parameter vectors and whose transition probabilities preserve the posterior. At each step, the method proposes a new state and uses an acceptance rule to decide whether to move to it. Under suitable ergodicity conditions, the distribution of the chain approaches the posterior, allowing its moments and other expectations to be estimated from samples \cite{Hastings1970,10.1007/978-3-031-08341-9_26}.

BayesWave, an algorithm used for LIGO gravitational-wave analysis \cite{cornish2015bayeswave}, is one example of this approach. Related Monte Carlo methods are also used for spin systems \cite{Wolff1989} and the equilibrium properties of interacting particles \cite{Metropolis1953}.

The proposal scale and orientation can strongly affect the efficiency of an MCMC calculation. Adaptive Metropolis methods use the covariance of past states to adjust the proposal distribution during sampling \cite{haario2001adaptive}. Tempering provides a separate approach: auxiliary chains sample modified target distributions to improve exploration between regions of high probability. Tian et al. combine covariance adaptation with auxiliary tempering for trans-dimensional curve fitting \cite{Tian2024}.

Past work \cite{haario2001adaptive,Tian2024} has shown that covariance-scaled step sizes produce better convergence in certain cases. However, computation of the covariance matrix scales unfavorably: for a problem with $d$ features, computing the covariance from $N$ history vectors costs $O(Nd^2)$ arithmetic operations, or $O(d^2)$ per incremental update. Our work generates a history-shaped proposal step that addresses this problem. 

Quantum processors store and manipulate information in quantum states, providing alternative approaches to computational problems \cite{Preskill2018}. Quantum-walk implementations of Metropolis--Hastings transitions have been developed, including explicit circuits that reduce some of these costs \cite{lemieux2020efficient}, but covariance-scaled step methods have yet to be explored. One major limitation is that calculating covariance using hardware-native quantum gates tends to be very expensive~\cite{Buhrman2001,Lloyd2013}. However, it is interesting to ask whether there exist algorithms which have a more natural representation in terms of native quantum operations which generate the same covariance-scaled steps.

In this work, we develop theory for and implement coherent circuits which use the pair-difference covariance identity to generate covariance-scaled steps. To reduce finite-mesh covariance error, we use adaptive mesh refinement (AMR) to focus the mesh around the walk, improving precision for a few extra qubits. This coherent refinement uses bounds from the known step basis vectors, rather than visits to a posterior probability distribution. We measure how closely these steps reproduce their intended covariance, compare them with other methods using existing estimates of covariance, and examine when AMR performs better than a fixed local mesh.

The rest of this paper is organized as follows:
We begin in Section~\ref{sec:quantum_random_walk} by outlining the general quantum random walk problem.
In Section~\ref{sec:covariance}, we explore two covariance-scaled step generation methods whose summed substeps approach the desired Gaussian step distribution by the central limit theorem.
In Section~\ref{sec:amr}, we present adaptive mesh refinement as an additional optimization at the level of mesh construction to reduce finite-mesh covariance error.
Next, in Section~\ref{sec:quantum_algorithm}, we detail the full algorithm, integrating covariance-scaled random walks and adaptive mesh refinement and quantifying the cost of each method.
Then, in Section~\ref{sec:results}, we show results from our improvements based on test cases which benchmark the performance of our methods on different problems.
Finally, in Section~\ref{sec:discussion}, we discuss our results and outline future work necessary for full adaptive quantum MCMC.

\section{\label{sec:quantum_random_walk} Overview of quantum random walks}

We begin by outlining the general quantum random walk problem and the base approach we take. This initial discussion does not feature covariance-scaled step generation or adaptive mesh refinement, but it is intended to give a general framework for quantum random walks.

We begin with the following mathematical backdrop, formalizing the discussion surrounding Equation~\eqref{eq:bayes_theorem} in a curve-fitting setting \cite{Tian2024}. Let $\Psi_{\bm\xi}(\bm{t})$ be a model parameterized by $\bm\xi \in \Xi$ which takes in some input $\bm{t} \in T$, where $\Xi \subseteq \R^d$ is assumed to be some real parameter space and $T \subseteq \R^m$ is assumed to be some real input space. For example, $\Psi$ may be a fitting ansatz parameterized by $\bm\xi$ for data points $\left(\bm{t}, \Psi_{\bm\xi}(\bm{t}) + \bm\varepsilon\right)$, where $\bm\varepsilon$ is some observational noise vector. The parameter vector $\bm\xi$ is distributed according to some unknown joint probability distribution $\bm\xi \sim \pi(\bm\xi)$. The goal of our algorithm is to construct proposals for $\bm\xi$ which allow us to estimate properties of $\pi(\bm\xi)$, such as its moments.

Given predetermined model inputs $\bm{t}$ and observed data $\bm{y}$, we seek to sample from the posterior distribution given by Bayes' theorem:
\begin{align}
    \pi(\bm\xi \mid \bm{y}, \bm{t}) = \dfrac{p(\bm{y} \mid \bm\xi, \bm{t}) \pi(\bm\xi)}{p(\bm{y} \mid \bm{t})}.
    \label{eq:posterior_distribution}
\end{align}
Here, $p(\bm{y} \mid \bm\xi, \bm{t})$ represents the probability of observing the data given the model parameters and inputs, while $\pi(\bm\xi)$ represents the prior distribution of the parameters.

So, we must construct a random walk on a Markov chain of parameter vectors whose stationary distribution is the posterior distribution in Equation~\eqref{eq:posterior_distribution}. To formalize the walk, let $X_N = \left[\bm\xi^{(1)}, \cdots, \bm\xi^{(N)}\right] \in \R^{d \times N}$ be a parameter sample matrix whose columns $\bm\xi^{(i)}$ are past parameter vectors. Then, one generates a new proposal as
\begin{align}
    \bm\xi^{(N+1)}_r = \bm\xi^{(N)} + \bm\Delta^{(N+1)},
\end{align}
where $\bm\Delta^{(N+1)}$ is some step vector which (possibly among other things) can be fixed or adaptive, often based on the data history. Note that the $r$ subscript indicates that this is just a \textit{proposal}, indexed by $r$; in Metropolis--Hastings, each proposal is drawn and accepted with probability $\alpha_r$ for a move from $\bm\xi$ to $\bm\xi_r$, given by~\cite{Metropolis1953,Hastings1970}
\begin{align}
    \alpha_r(\bm\xi,\bm\xi_r) = \min\left(1, \frac{\pi(\bm\xi_r)q(\bm\xi_r,\bm\xi)}{\pi(\bm\xi)q(\bm\xi,\bm\xi_r)}\right).
\end{align}
If a proposal is rejected, then the chain stays at $\bm\xi$.
For proposals with asymmetric parameter space dimensions, the ratio includes the forward and reverse proposal densities $q$, but reduces to unity in the symmetric case. History-dependent adaptation requires additional conditions to preserve convergence to the target \cite{RobertsRosenthal2007}.
This paper implements proposal-step and mesh methods, while a full MCMC algorithm with acceptance is left for future work.

In terms of a quantum algorithm, this can be framed as follows. Suppose one has $d$ parameters, each of which takes values from a (possibly different) \textit{finite} set of cardinality $2^b$. Although it is not necessary for the number of values to be a power of two, it is here taken for convenience, and this is the most efficient choice in the case of qubit computation, as will become clear shortly.

With such a parameterization and a further assumption that parameter choices do not constrain one another, there are $2^{db}$ possible parameter vectors, requiring $d$ registers of $b$ qubits each. Labelling each of these states with a binary label $p$, we can now encode each of these parameter vectors into a qubit state $\ket{p}$. These states are linearly independent and thus form a basis for a finite-dimensional Hilbert space $\H_P$ equal to their span, labelled $P$ because it is specifically the parameter space. Any state in $\H_P$ can be written as
\begin{align*}
    \ket{\xi}_P &= \sum_{p=0}^{2^{db}-1} c_p \ket{p},
\end{align*}
where $c_p \in \C$ are probability amplitudes and thus have total squared magnitude equal to unity. A random step on the parameter space thus corresponds to any operator $\O : \H_P \to \H_P$. Although any operator on the space can be used as a random step, we will specifically restrict ourselves to unitary operators, which admit an inverse given by their Hermitian adjoint: $$\U: \H_P \to \H_P, \qquad \U^{-1} = \U^\dagger \defeq (\U^\ast)^\top.$$ These operators are convenient because they correspond to physical transformations on a closed system and thus can be implemented directly on a quantum computer with no ancillary resources; non-unitary random walk steps are possible but would require a unitary encoding method such as linear combination of unitaries which constructs a unitary operator on a larger space with the desired non-unitary effect on a subspace \cite{ChildsWiebe2012}. Thus, formulating a quantum random walk on this space now amounts to formulating a unitary operator (or multiple thereof) on linear combinations of parameter vectors in $\H_P$ which performs the desired physical transformation.

Many such operators can be defined on this parameter space; as an illustrative example, one can define a single-increment operator $\U_{+1}$ on the register of one parameter as
\begin{align}
    \U_{+1} &= \sum_{p=0}^{2^{b}-1} \ket{p+1 \mod{2^{b}}} \bra{p}.
    \label{eq:increment_unitary}
\end{align}
This operator is most easily interpreted as taking each state $\ket{p}$ to the state $\ket{p+1}$ with no relative amplitude change, with a mod operator which enforces periodic boundary conditions in parameter space. From this operator, one can define a multi-increment operator as $\U_{+x} = \U_{+1}^x$. By taking the inverse, one can also define a multi-decrement operator as $\U_{-x} = \U_{+x}^{-1}$.

\section{\label{sec:covariance} Covariance-scaled step generation}

In this section, we aim to improve the convergence of quantum random walks. The authors of Reference~\cite{Tian2024} show that scaling the step distribution by the covariance of previously sampled parameter vectors can improve convergence. Intuitively, this scaling accounts for parameter correlations during the exploration of the posterior distribution.

Given a previous proposal $\bm\xi^{(N)}$ and the exact covariance matrix $\Sigma_{\bm\xi}$ of the posterior, one would like to generate a new $r$-th proposal
\begin{align}
    \bm\xi^{(N+1)}_r = \bm\xi^{(N)} + \bm\Delta^{(N+1)}(\Sigma_{\bm\xi}),
\end{align}
where $\bm\Delta^{(N+1)}(\Sigma_{\bm\xi})$ now explicitly depends on the covariance matrix $\Sigma_{\bm\xi}$. For the purposes of this work, we always take the covariance to be that of the specified $N$-vector history, but histories can also be subsampled or stored in an archive \cite{haario2001adaptive,terbraak2008demcz}.

There is one significant limitation, however. The true covariance matrix of the parameter vector is given by
\begin{align*}
    \Sigma_{\bm\xi} = \Edef{\pi}[(\bm\xi - \bm\mu) (\bm\xi - \bm\mu)^\top],
\end{align*}

where $\bm\mu = \Edef{\pi}[\bm\xi]$. Importantly, these expectations are with respect to the posterior distribution $\pi$, and thus are difficult to compute, so we must instead find some estimator of $\Sigma_{\bm\xi}$ based on a set of proposals.

To obtain an estimator based on available samples, define the historical sample mean of the parameter sample matrix $X_N$ to be
\begin{align}
    \widehat{\bm\mu}_N = \dfrac{1}{N} \sum_{i=1}^N \bm\xi^{(i)}.
\end{align}
The historical sample covariance matrix of $X_N$ is then
\begin{align}
    \widehat\Sigma_N = \dfrac{1}{N-1} \sum_{i=1}^N (\bm\xi^{(i)} - \widehat{\bm\mu}_N) (\bm\xi^{(i)} - \widehat{\bm\mu}_N)^\top.
    \label{eq:sample_Sigma}
\end{align}
Because the parameter vectors $\bm\xi^{(i)}$ are generally not i.i.d., this estimator can be biased. Then, to generate the next (proposed) sample, i.e. $\bm\xi^{(N+1)}$, we take the most recent sample, i.e. $\bm\xi^{(N)}$, and add a perturbation distributed as $\Delta^{(N+1)} \sim \Normal{0, \nu I_d + \gamma^2 \hat\Sigma_N}$, where $I_d \in \R^{d \times d}$ is the identity matrix on the parameter space and $\gamma \in \R$ is used to scale the covariance.

On classical processors, Equation~\eqref{eq:sample_Sigma} for the sample covariance can be directly computed via matrix arithmetic operations. Existing quantum algorithms can estimate covariance-related quantities, but each estimate must be read out and then turned into a step. We describe these existing methods in Table \ref{tbl:covariance_qualgorithms} and Appendix~\ref{sec:appendix-comparison-methods}.

For our specific application, however, it is worth noting that obtaining a precise estimate for the full matrix is not necessary. Even if the sample covariance matrix could be efficiently calculated to high precision, it is still only an estimator for the true covariance matrix, so there is anyway non-negligible uncertainty in its matrix elements. Moreover, the covariance is only used to size a Gaussian distribution for the update vector, so there is additional tolerance for the accuracy of the estimator.

With these considerations in mind, we can now construct estimators which (1) generate covariance-scaled step vectors directly without computing the full matrix and (2) can be assessed by the covariance of their generated steps. In particular, we construct a \textit{pair sum estimator} and a \textit{single random pair estimator} (a simplification of the pair sum estimator). Instead of generating a single covariance-scaled step, these methods, detailed below, construct \textit{substeps} whose normalized sum converges in distribution to a Gaussian with the desired covariance.

Classical differential-evolution MCMC also constructs proposals from differences
between sampled parameter vectors \cite{terbraak2006demc,terbraak2008demcz}.
Here, we study coherent circuits that apply history differences directly and
the effect of representing these steps on a finite mesh.

\subsection{Pair sum}
\label{sec:pair-sum}

Roughly speaking, the sample covariance of a data matrix quantifies how different parameters vary with respect to one another. So, we expect that we should be able to lazily construct a random walk by perturbing the current state by \textit{differences} of previous samples. Thus, it is natural to begin with the pair-difference identity \cite{Hayes2011}:
\begin{align}
  \widehat\Sigma_N = \dfrac{1}{N(N-1)} \sum_{1 \leq a < b \leq N} (\bm\xi^{(a)}-\bm\xi^{(b)})(\bm\xi^{(a)} - \bm\xi^{(b)})^{\mathsf T}.
    \label{eq:pair-difference-identity}
\end{align}
This formula requires $O(N^2 d^2)$ operations, as opposed to the $O(Nd^2)$ required for the formula in Equation~\eqref{eq:sample_Sigma}, so it does not itself provide a speedup. However, we now demonstrate its power in constructing steps.

Let $R_{ab}$ be independent random variables with sample space $\{-1, 0, +1\}$ and mass function
\begin{align}
    \P[R_{ab} = r] &=
        \begin{cases}
            q/2, & r = \pm 1 \\
            1-q, & r = 0,
        \end{cases}
    \label{eq:random_signs}
\end{align}
where
\begin{align}
    q = \dfrac{\gamma^2}{N(N-1)}
\end{align}
and
\begin{align}
    \gamma^2 = \dfrac{2.38^2}{d}
\end{align}
is a common choice motivated by asymptotic optimal-scaling results for random-walk Metropolis under particular target assumptions~\cite{Roberts1997}. It is worth noting that Equation~\eqref{eq:random_signs} is only a valid probability for $q \leq 1$, which is satisfied whenever $N \geq 3$.
Now, let $\bm\iota$ be an independent isotropic shift vector with $\E[\bm\iota] = 0$ and $\E[\bm\iota \bm\iota^\top] = \nu I_d$ with isotropic scale $0 \leq \nu \leq 1$, used to regularize small step vectors. Then, define the \textit{pair sum} step vector
\begin{align}
  \bm\Delta^{(N+1)} = \bm\iota + \sum_{1 \leq a < b \leq N} R_{ab} (\bm\xi^{(a)}-\bm\xi^{(b)}).
    \label{eq:pair-sum-step}
\end{align}
In mesh cells, the step satisfies
\begin{align}
    \E[\bm\Delta^{(N+1)}\mid X_N] &= 0, \\
    \operatorname{Cov}(\bm\Delta^{(N+1)}\mid X_N) &= \nu I_d + \gamma^2 \widehat\Sigma_N.
    \label{eq:pair-sum-covariance}
\end{align}
With finitely many history pairs and signs, the step distribution is still discrete, so any finite number of steps cannot be Gaussian. However, independent substeps using fresh coins and the same fixed history are identically distributed and converge in distribution by the Lindeberg--L\'evy central limit theorem, i.e. over $L$ substeps
\begin{align}
    \dfrac{1}{\sqrt{L}} \sum_{k=1}^L \bm\Delta^{(N+1)}_k \overset{d}{\longrightarrow} \Normal{0, \nu I_d + \gamma^2 \widehat\Sigma_N},
    \label{eq:fixed-history-clt}
\end{align}
as desired. The same distribution can also be sampled classically by drawing the pair signs.

This suggests the following step generation protocol:
\begin{enumerate}
    \item At step $N+1$, we begin with the history $X_N = \left[\bm\xi^{(1)}, \cdots ,\bm\xi^{(N)}\right]$.
    \item We enumerate all unordered pairs of states in $X_N$.
    \item For each pair, we flip a ``lazy coin'' with event probabilities given by Equation~\eqref{eq:random_signs}.
    \item For each pair $(a,b)$, we add $R_{ab}(\bm\xi^{(a)}-\bm\xi^{(b)})$ to the current parameter vector.
    \item We add an additional isotropic increment.
\end{enumerate}
Each of the $L$ substeps uses the same history $X_N$ and new coins, so that they are generated independently.

We emphasize that this method is a \textit{proxy} estimator because it does not output $\widehat\Sigma_N$, only steps with matching covariance as this is sufficient for our purposes. We use this technique for our next method as well, which builds upon pair sum while simplifying calculations further.

\subsection{\label{sec:single-random-pair} Single random pair}

Much of the complexity in the previous method arises from the triple summation: two summations for the step vector followed by an additional summation over $L$ substeps. Rather than summing over all difference pairs, we would like to sum over a minimal number of pairs. A first guess may be to find the ``most significant'' pair differences and only sum that subset, but we claim that a uniformly selected pair with a random sign has the required covariance before rounding, although its finite-step Gaussian approximation can differ from pair sum. To construct such a step, first select an unordered pair $(a,b)$ uniformly from $1 \leq a < b \leq N$. Scale each element of the pair as
\begin{align}
    \widetilde{\bm\xi}^{(a)} = \dfrac{\gamma}{\sqrt2} \bm\xi^{(a)}.
\end{align}
Let $R$ be a random sign with sample space $\{\pm 1\}$ and mass function
\begin{align}
    \P[R = \pm 1] &= \dfrac12.
\end{align}
Then, define the \textit{single random pair} step vector
\begin{align}
    \bm\Delta^{(N+1)} = \bm\iota + R(\widetilde{\bm\xi}^{(a)} - \widetilde{\bm\xi}^{(b)}).
    \label{eq:single-pair-step}
\end{align}
By Equation~\eqref{eq:pair-difference-identity}, a uniformly chosen unscaled pair difference has covariance $2\widehat\Sigma_N$, so the rescaling gives covariance $\gamma^2\widehat\Sigma_N$. Without the sign, its mean can be non-zero, but multiplication by the random sign fixes the mean to zero without varying the covariance, since the random sign is independent of the difference. On the mesh, the basis vectors for each step are rounded to whole cells, discussed more explicitly in Section~\ref{sec:quantum_algorithm}. At fixed history, normalized sums of independent draws converge to a Gaussian with the covariance of these implemented rounded differences plus the isotropic term.
This suggests the following step generation protocol: \begin{enumerate}
    \item At step $N+1$, we begin with the history $X_N = \left[\bm\xi^{(1)}, \cdots ,\bm\xi^{(N)}\right]$.
    \item We select a single random pair of states from $X_N$.
    \item We flip a fair coin to decide the sign.
    \item We add the scaled difference $\widetilde{\bm\xi}^{(a)}-\widetilde{\bm\xi}^{(b)}$ to the current parameter vector for $R=+1$ and subtract it for $R=-1$.
    \item We add an additional isotropic increment.
\end{enumerate}
Each of the $L$ substeps uses the same history $X_N$ and new coins, so that they are generated independently.

As pointed out for the pair sum method, these methods are proxies for the covariance. Both are computationally advantageous because they apply signed history differences directly, avoiding explicit covariance matrix readout and a separate Gaussian step preparation stage.

\section{\label{sec:amr} Adaptive mesh refinement}

\begin{figure*}[t]
    \centering
    \input{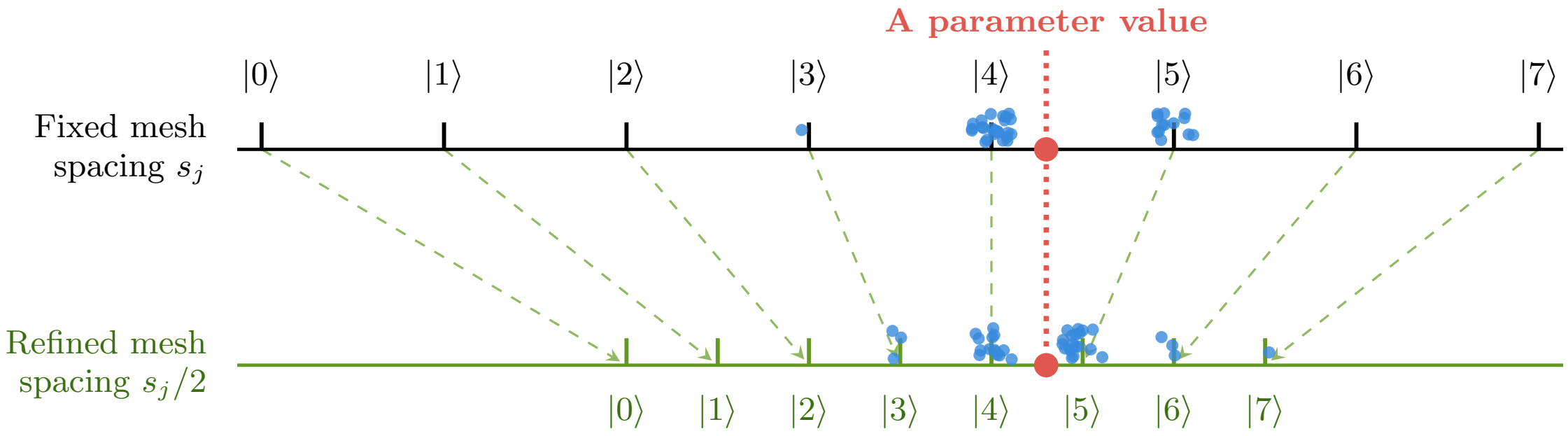}%
\begin{qvfit}
\definecolor{gridgreen}{HTML}{639922}%
\definecolor{gridtext}{HTML}{3B6D11}%
\definecolor{datablue}{HTML}{378ADD}%
\definecolor{truered}{HTML}{E0574F}%
\begin{tikzpicture}[x=1.15cm,y=0.85cm,>=stealth]

  \foreach \p in {0,...,7}{
    \draw[gridgreen!70,dashed,line width=0.6pt,->,shorten >=2pt] ({6+(\p-4)*1.5},1.2) -- ({6+(\p-4)*0.75},-1.2);
  }

  \draw[line width=0.9pt] (-0.2,1.2) -- (10.7,1.2);
  \foreach \p in {0,...,7}{
    \draw[line width=1.1pt] ({6+(\p-4)*1.5},1.2) -- ({6+(\p-4)*1.5},1.5);
    \node[above=1pt,font=\small] at ({6+(\p-4)*1.5},1.65) {$\lvert\p\rangle$};
  }
  \foreach \x/\y in {
    4.440/0.215, 6.029/0.205, 5.841/0.229, 6.057/0.189, 6.144/0.396, 5.840/0.210, 6.035/0.207, 6.163/0.169,
    6.135/0.184, 6.131/0.096, 6.120/0.363, 6.022/0.170, 5.963/0.106, 5.925/0.246, 6.007/0.229, 6.127/0.137,
    6.096/0.370, 5.951/0.081, 6.109/0.323, 5.995/0.393, 5.918/0.322, 6.050/0.199, 6.095/0.098, 5.935/0.238,
    6.158/0.335, 5.849/0.285, 7.377/0.201, 7.658/0.159, 7.365/0.394, 7.403/0.272, 7.419/0.400, 7.586/0.348,
    7.365/0.190, 7.621/0.166, 7.367/0.368, 7.422/0.273, 7.395/0.104, 7.497/0.290, 7.592/0.396
  }{
    \fill[datablue,opacity=0.8] (\x,1.2+\y) circle[radius=0.0575cm];
  }

  \draw[gridgreen,line width=0.9pt] (-0.2,-1.2) -- (10.7,-1.2);
  \foreach \p in {0,...,7}{
    \draw[gridgreen,line width=1.1pt] ({6+(\p-4)*0.75},-1.2) -- ({6+(\p-4)*0.75},-0.9);
    \node[gridtext,below=1pt,font=\small] at ({6+(\p-4)*0.75},-1.35) {$\lvert\p\rangle$};
  }
  \foreach \x/\y in {
    5.257/-0.307, 5.186/-0.381, 5.197/-0.073, 5.902/-0.112, 6.047/-0.117, 5.985/-0.178, 6.100/-0.165,
    5.911/-0.164, 5.895/-0.296, 6.008/-0.310, 5.870/-0.349, 6.015/-0.411, 6.166/-0.065, 6.035/-0.151,
    6.066/-0.109, 6.023/-0.334, 6.024/-0.169, 6.833/-0.396, 6.674/-0.100, 6.714/-0.207, 6.713/-0.402,
    6.662/-0.080, 6.585/-0.234, 6.671/-0.236, 6.816/-0.176, 6.624/-0.388, 6.643/-0.172, 6.588/-0.280,
    6.661/-0.329, 6.726/-0.358, 6.694/-0.341, 6.604/-0.187, 6.689/-0.207, 6.654/-0.165, 6.911/-0.089,
    6.749/-0.386, 7.487/-0.220, 7.507/-0.108, 7.398/-0.312, 8.283/-0.142
  }{
    \fill[datablue,opacity=0.8] (\x,-1.2-\y) circle[radius=0.0575cm];
  }

  \draw[truered,dotted,line width=1.4pt] (6.450,2.3) -- (6.450,-1.2);
  \fill[truered] (6.450,1.2) circle[radius=0.115cm];
  \fill[truered] (6.450,-1.2) circle[radius=0.115cm];
  \node[truered,font=\small\bfseries,anchor=south] at (6.450,2.3) {A parameter value};

  \node[anchor=east,align=right] at (-0.35,1.2) {Fixed mesh\\spacing $s_j$};
  \node[anchor=east,align=right,text=gridtext] at (-0.35,-1.2) {Refined mesh\\spacing $s_j/2$};
\end{tikzpicture}
\end{qvfit}%
    \caption{A visualization of one refinement step for the $j$-th parameter based on many histories and potential next points (blue points). In order to increase resolution with minimal increase in qubit count, we relabel the positions each state corresponds to rather than naively increasing the mesh resolution globally. This only refines the mesh locally about the walk. Before each step of the walk, each group $g$ of histories is given the finest spacing $s_j/2^{z_j(g)}$ on which all of its histories and every point the next step can reach still fit; the mesh stays centered on the initial value $\xi_j^{(0)}$. If the walk has begun to converge around the true value (red), then each refinement will double the mesh point density in the vicinity of the true value, reducing discretization errors.}
    \label{fig:amr_grid_samples}
\end{figure*}

As described in Section~\ref{sec:quantum_random_walk}, the basic quantum random walk algorithm uses a discretized mesh, where each mesh point corresponds to a parameter vector. Every step is rounded to whole mesh cells, so a coarse mesh limits the accuracy of our algorithm. So, one could increase both the accuracy and precision by using a uniform mesh which is extremely fine, reducing discretization error throughout the domain. However, this would yield a very high qubit cost even though we need to resolve only the region recently explored by the walk. Adaptive mesh refinement (AMR) instead refines the mesh only where it is needed \cite{BergerOliger1984}.

At a high level, AMR is simply implemented by varying the parameter value to which each qubit state corresponds, as visualized in Figure~\ref{fig:amr_grid_samples}. Halving the spacing between points allows us to resolve smaller steps, but it also halves the range of parameter values the mesh covers, so we also lose the ability to store histories which have left the mesh. This loss may be tolerable if older samples are not desired, but, for the sake of generality, we work under the constraint that a refined mesh is valid only if every history fits on the mesh, so that we always have the full history available for access, and every point the next step could potentially reach also fits on the mesh, so that we do not need to immediately redefine the mesh on the next step.

To estimate these ranges before executing the walk, let us formalize the walk in a specific manner. Let us first define a fixed set of \textit{step basis vectors} $\{\bm{v}_1, \ldots, \bm{v}_d\}$. At each history step $i$, each basis vector is added or subtracted with equal probability, due to our random signs formulation. The \textit{history sign} $c_{i,\ell}=\pm1$ records the specific choice for basis vector $\bm{v}_\ell$. Storing history signs is sufficient for full history reconstruction. To see this, observe that, given the initial parameter vector $\bm\xi^{(0)}$, the $i$-th history can be written as
\begin{align}
    \bm\xi^{(i)} &= \bm\xi^{(0)} + \sum_{t=1}^{i} \sum_{\ell=1}^{d} c_{t,\ell} \bm{v}_\ell,
    \label{eq:history-from-coins}
\end{align}
which only requires the initial parameter vector and the history signs. In fact, since we use the pair differences, we can actually write the difference between the $a$-th and $b$-th histories as (assuming $a < b$)
\begin{align}
    \bm\xi^{(b)} - \bm\xi^{(a)} &= \sum_{t=a+1}^{b} \sum_{\ell=1}^{d} c_{t,\ell} \bm{v}_\ell.
    \label{eq:history-difference-from-coins}
\end{align}
For example, $\bm\xi^{(3)}$ is $\bm\xi^{(1)}$ plus the moves made at steps 2 and 3, so $\bm\xi^{(3)}-\bm\xi^{(1)}$ is the sum of those two moves. A pair difference is therefore a sequence of adders, each controlled by a history sign, showing that this formalism is sufficient.

Now, for $d=2$ as an example, each history step moves by $\pm(\bm{v}_1+\bm{v}_2)$ or $\pm(\bm{v}_1-\bm{v}_2)$, so how far a history can diverge from the initial value along each parameter is set by the number of steps whose two signs differ as this corresponds to the number of steps moving in different directions. We can compute this scale using the following equation:
\begin{align}
    g = \abs{\{i \in \{1,\ldots,N\} : c_{i,1} \neq c_{i,2}\}}.
\end{align}
Histories with different values of $g$ can cover very different parameter ranges, so we group histories by their value of $g$ and compute a separate mesh spacing for each value, written $s_j(g)$.

The AMR scheme operates as follows:
\begin{enumerate}
    \item Before each step of the random walk, we classically construct a table of every history from the history signs and the basis vectors.
    \item We group all possible histories by their value of $g$.
    \item For each group $g$ and each parameter index $j$, we test the spacings $s_j/2^z$ for multiple refinement levels $z = 0, 1, 2, \ldots$ up to a fixed maximum level and pick the finest mesh which captures every history and every possible next proposal, giving the final accepted spacing for each group: $$s_j(g) \longrightarrow \frac{s_j}{2^{z_j(g)}}.$$
\end{enumerate}
An example refinement step is shown in Figure~\ref{fig:amr_grid_samples} for one parameter.

\begin{figure*}[t]
    \centering
    \includegraphics[width=\linewidth]{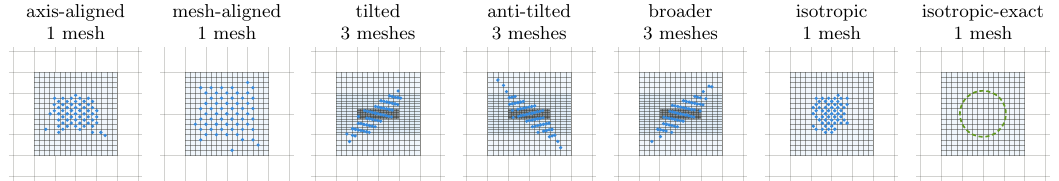}
    \caption{A comparison of the seven different data geometries we consider in this work, each on a two-dimensional mesh where each axis corresponds to a parameter. Each blue point corresponds to a sample generated by the pair sum method; the shaded regions are the meshes AMR uses for the different groups $g$. For isotropic-exact, the dashed contour shows two standard deviations of the samples instead. While both the axis-aligned and mesh-aligned examples are axis-aligned and thus \textit{can} be exactly labelled by a rectangular mesh, the data in the axis-aligned example happens to sit off the current mesh, while the mesh-aligned example happens to sit on the current mesh. Thus, the axis-aligned case is expected to benefit from AMR. The tilted and anti-tilted examples are the same up to a reflection about the vertical axis, and are included to show that the method is not biased to any specific orientation of the parameter values (i.e. reversing the order of the labels). The broader example is the tilted example with basis vectors and local mesh both four times wider, so it is identical in mesh cells and tests that the results do not depend on the overall scale. The isotropic example has axis-aligned basis vectors of equal length which, like axis-aligned, sit off the current mesh. The isotropic-exact tests a special case of isotropic data which happens to fall exactly on a rectangular mesh.}
    \label{fig:amr_data_geometries}
\end{figure*}

As an important aside, we note that under this formalism, the covariance of each history step is given by $\sum_\ell\bm{v}_\ell\bm{v}_\ell^{\mathsf T}$, so the choice of the basis vectors factors significantly into the shape of the sample covariance. If one were to vary each parameter separately, this would be treating them as independent quantities, which is not the case in general. Instead, the basis vectors can be ``tilted'' such that the relative magnitudes and signs prescribe known correlations. To make this explicit, consider the seven two-dimensional step geometries visualized in Figure~\ref{fig:amr_data_geometries}: axis-aligned, mesh-aligned, tilted, anti-tilted, broader, isotropic, isotropic-exact.
One must also consider that if the basis vectors do not align exactly with the mesh, then additional rounding error will be accrued in turning the basis vectors into valid steps on the mesh, which happens to test the AMR methodology itself since a well-constructed mesh should be able to minimize this rounding error.

\section{\label{sec:quantum_algorithm} The quantum algorithm}

\begin{figure*}[p]
    \centering
    \input{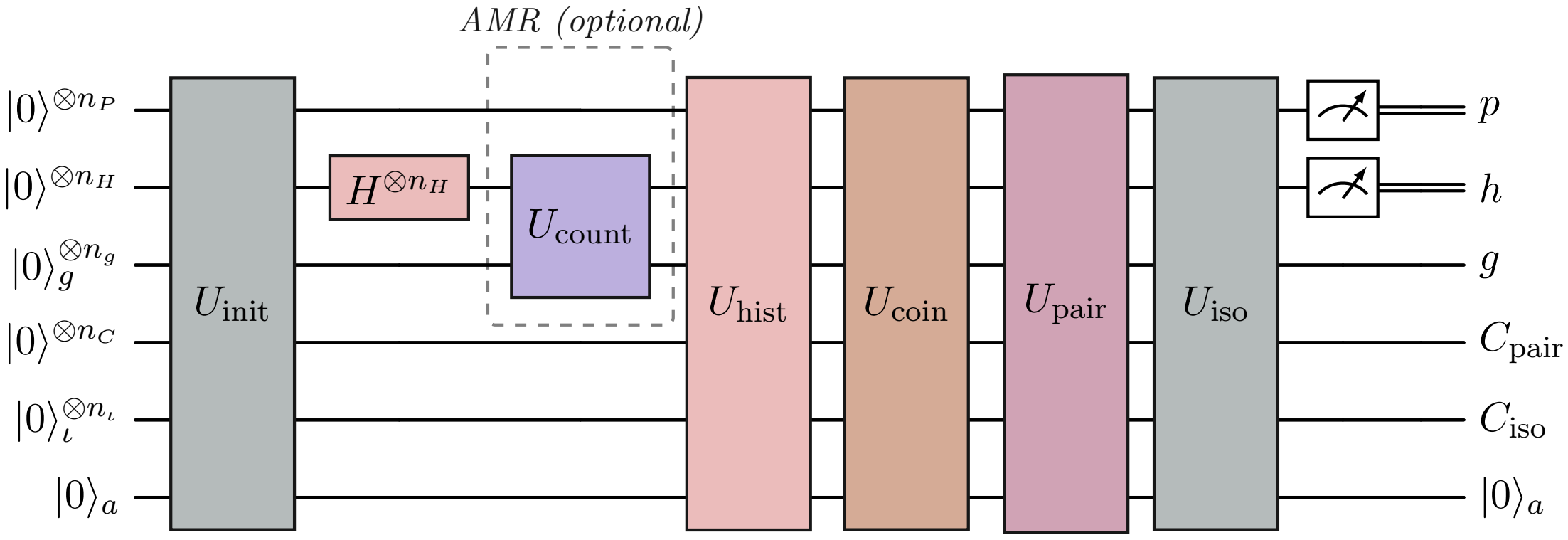}
    \caption{One substep of the pair-sum circuit (Section~\ref{sec:pair-sum}). $U_{\mathrm{init}}$ initializes the starting parameter vector, and the Hadamard gates prepare the history signs. $U_{\mathrm{count}}$ computes the AMR group $g$ and is left out on a fixed mesh. $U_{\mathrm{hist}}$ compiles history states according to Equation~\eqref{eq:history-from-coins}. The pair coin register $C_{\mathrm{pair}}$ assigns each pair a move and sign qubit. Then, $U_{\mathrm{coin}}$ flips the lazy coin, with a move qubit deciding whether a pair is used with probability $q$ and a sign qubit deciding whether it is added or subtracted. The signed pair differences are then added to the overall sum with $U_{\mathrm{pair}}$. Then an isotropic shift $\iota$ is added by $U_{\mathrm{iso}}$ to move left or right along each parameter direction using the coins in $C_{\mathrm{iso}}$ to assign probabilities. Lastly, $U_{\mathrm{coin}}$, $U_{\mathrm{pair}}$, and $U_{\mathrm{iso}}$ are repeated for the $L$ substeps with new coins. Register sizes are given in Table~\ref{tbl:qubit-costs}.}
    \label{fig:pair-sum-circuit}
\end{figure*}

\begin{figure*}[p]
    \centering
    \input{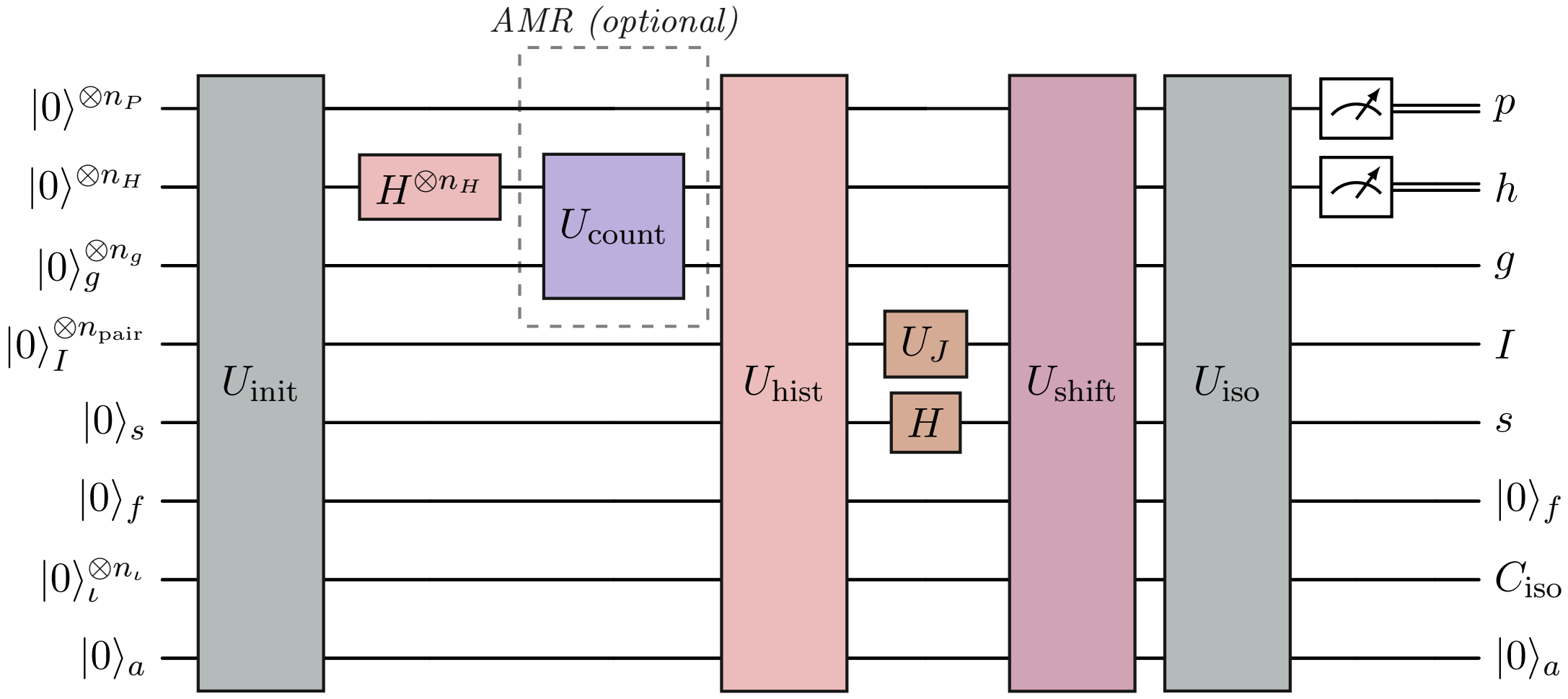}
    \caption{One substep of the single-random-pair circuit (Section~\ref{sec:single-random-pair}). The history and the optional AMR counter are prepared as in Figure~\ref{fig:pair-sum-circuit}. $U_J$ puts the pair-label register in an equal superposition of the $J$ labels so that each term in the superposition adds exactly one pair. Then, the Hadamard gate applies signs to the pair and $U_{\mathrm{shift}}$ scales the difference by $R$ using scaled basis vectors according to Equation~\eqref{eq:single-pair-step}. Then an isotropic shift $\iota$ is added by $U_{\mathrm{iso}}$ to move left or right along each parameter direction using the coins in $C_{\mathrm{iso}}$ to assign probabilities. Lastly, like before $U_J$ through $U_{\mathrm{iso}}$ are repeated for the $L$ substeps with new coins. Register sizes are given in Table~\ref{tbl:qubit-costs}.}
    \label{fig:single_pair_circuit}
\end{figure*}

In this section, we outline the full quantum random walk algorithm, based on the general quantum random walk described in Section~\ref{sec:quantum_random_walk} with the covariance-scaled step generation methods from Section~\ref{sec:covariance} and the adaptive mesh refinement methodology from Section~\ref{sec:amr}. Figures~\ref{fig:pair-sum-circuit} and~\ref{fig:single_pair_circuit} show the full circuits for the pair sum and single random pair methods. All circuits correspond to a single step of the random walk; a walk is performed by repeating the circuits many times. Table~\ref{tbl:qubit-costs} gives the width of each register.

For pair sum, the subscript $P$ indicates the parameter register, $H$ indicates the history-sign register, $g$ indicates the AMR group label register, $C_{\mathrm{pair}}$ indicates the pair-coin register, $C_{\mathrm{iso}}$ indicates the isotropic-coin register, and $a$ indicates a work qubit. The single random pair circuit replaces the pair-coin register $C_{\mathrm{pair}}$ with a pair-label register $I$, a sign qubit $s$ and a flag qubit $f$. We summarize their purposes below:
\begin{itemize}
    \item The parameter register stores the parameter vector as $d$ integer mesh labels, with one for each parameter.
    \item The history-sign register stores the history signs $c_{i,\ell}$, with one for each history step and basis vector. Given the signs, the history vector can be rebuilt by adders controlled by the signs.
    \item The AMR group label register stores the history group label $g$ of Section~\ref{sec:amr} so that each addition is performed with group-dependent mesh spacings.
    \item The coin registers for either method store the random choices for each step. In pair sum, every unordered pair $(a,b)$ gets a move qubit and a sign qubit. In single random pair, the selected pair is flagged by a pair-label register and its sign is stored in an additional qubit.
    \item The isotropic shift register stores a move and a sign qubit for each parameter and substep.
    \item The work qubits are ancillas needed for controlled operations. The work qubit $a$ combines a history sign with a pair sign (and, with AMR, compares the two signs of each history step), and the single random pair's flag $f$ marks whether a history move belongs to the selected pair.
\end{itemize}

In general, the step basis vectors are not whole mesh steps, so we must round the steps. We can project the step basis vectors onto the mesh axes, the columns of a matrix $A$ ($A=I_d$ for our axis-aligned meshes), rescale by the spacing and any other constant method-dependent factors, and round component-wise. In practice, there are two such convenient rescalings:
\begin{align}
    \bm{m}_\ell(g) &= \operatorname{round}\left[\dfrac{A^{\mathsf T} \bm{v}_\ell}{\bm{s}(g)}\right], \label{eq:integer-grid-modes} \\
    \bm{\tilde{m}}_\ell(g) &= \operatorname{round}\left[\dfrac{\gamma}{\sqrt{2}} \dfrac{A^{\mathsf T} \bm{v}_\ell}{\bm{s}(g)}\right].
    \label{eq:scaled-integer-grid-modes}
\end{align}
The first variant $\bm{m}_\ell(g)$ is used to build the history in both methods and also to compute the pair sum steps. The second, rescaled variant $\bm{\tilde{m}}_\ell(g)$ is used to compute the single random pair steps in order to account for the extra scale factor found in Equation~\eqref{eq:single-pair-step}.
For pair sum, the step covariance in mesh cells is exactly $\nu I_d + \gamma^2 \widehat\Sigma_N$, where $\widehat\Sigma_N$ is the covariance of the rounded history. For the single random pair, the scaling of the basis vectors can contribute separately to the total error depending on the data geometry.

One step, corresponding to the quantum circuit in Figure~\ref{fig:pair-sum-circuit} or Figure~\ref{fig:single_pair_circuit}, is outlined as follows:
\begin{enumerate}
    \item $U_{\mathrm{init}}$ prepares the initial parameter vector $\bm\xi^{(0)}$.
    \item The Hadamard gates prepare the history signs.
    \item (If AMR) $U_{\mathrm{count}}$ computes all history group labels and stores them in the AMR group label counter register to control walks.
    \item $U_{\mathrm{hist}}$ adds $c_{i,\ell} \bm{m}_\ell(g)$ for every step $i$, sign $c_{i,\ell}$, and rounded basis vector $\bm{m}_\ell$, reconstructing the history.
    \item \textit{For pair sum:} When the circuit is compiled, we enumerate the unordered pairs and give each pair $(a,b)$ a move qubit and a sign qubit. During execution, $U_{\mathrm{coin}}$ constructs a lazy coin flip, where the choice of whether to move or not is set by a move qubit with probability $q$ and the direction of the move is set by a fair coin qubit. $U_{\mathrm{pair}}$ then adds the signed difference.
    \item \textit{For single random pair:} Instead of one coin per pair, $U_J$ puts a pair-label register in an equal superposition of the labels, so each pair is selected uniformly at random. A Hadamard gate gives the fair sign $R$. $U_{\mathrm{shift}}$ adds $R$ times the selected difference using the rescaled basis vectors, with a flag qubit identifying the history moves used for a pair.
    \item $U_{\mathrm{iso}}$ adds the isotropic shift $\bm\iota$, namely a move left or right along each parameter direction, each with probability $\nu/2$.
    \item (The previous pair sum or single random pair step and the isotropic step are both repeated for each of the $L$ substeps, with the same history but new coins.)
    \item We measure the parameter vector register and the history signs. The signs give $g$, from which the mesh and the most recent history can be reconstructed. Subtracting the most recent history from the measured parameter vector gives the sum of $L$ substeps, which we divide by $\sqrt L$ to compare with Equation~\eqref{eq:fixed-history-clt}.
\end{enumerate}
This procedure is repeated for many steps to perform a full random walk. The decomposed subcircuits can be found in Appendices~\ref{sec:appendix-covariance} and~\ref{sec:appendix-amr}.

\subsection{Cost and Complexity}

In Table~\ref{tbl:qubit-costs} and Table~\ref{tbl:subcircuit-costs}, we count the qubits and operations used by our methods, respectively. A few observations may be made from the tables. First, AMR adds space overhead due to the group labels and time overhead due to the grouping and refinement procedure: with AMR, each signed addition is repeated up to $N+1$ times, once for each counter value $g$. These costs primarily depend on the number of parameters and history size, not directly on the target mesh resolution. The selection of spacings also costs a classical enumeration of $2^{Nd}$ history signs.

We emphasize that these tables are intended as a high-level overview of the subcircuit sizes; the true runtime complexity also depends on hardware capabilities such as which gates and what degree of coupling are supported.

For the sake of comparison, Table~\ref{tbl:covariance_qualgorithms} lists the costs of the existing methods we compare against in Section~\ref{sec:results}.

\begin{table*}[p]
    \centering
    \begin{tabular}{@{}l@{\hspace{2em}}c@{\hspace{2em}}c@{}}
        \toprule
        Register & Pair sum & Single random pair \\
        \midrule
        Parameter vector & $db$ & $db$ \\
        History signs & $Nd$ & $Nd$ \\
        AMR group labels & $\lceil\log_2(N+1)\rceil$ & $\lceil\log_2(N+1)\rceil$ \\
        Pair coins, or pair label and sign & $2LJ$ & $L(\lceil\log_2 J\rceil+1)$ \\
        Isotropic coins (move and sign) & $2dL$ & $2dL$ \\
        Work bit for the combined sign & $1$ & $1$ \\
        Work bit for pair membership & $0$ & $1$ \\
        \bottomrule
    \end{tabular}
    \caption{A summary of the registers used by the pair sum and single random pair circuits and their widths. Here, $b$ is chosen to be the number of qubits per parameter, $J = \binom{N}{2}$ is the number of unordered history pairs. When simulations are performed on a fixed mesh, the AMR group labels register is not needed.}
    \label{tbl:qubit-costs}
\end{table*}

\begin{table*}[p]
    \centering
    \begin{tabular}{@{}lccc@{}}
        \toprule
        Subcircuit & Repetitions & Pair sum & Single random pair \\
        \midrule
        Initialization & 1 & \parbox[c]{5cm}{\centering\strut $\le db$ $X$ gates\strut} & \parbox[c]{5cm}{\centering\strut $\le db$ $X$ gates\strut} \\
        History preparation & 1 & \parbox[c]{5cm}{\centering\strut $Nd$ $H$ gates, $Nd^2$ signed additions\strut} & \parbox[c]{5cm}{\centering\strut $Nd$ $H$ gates, $Nd^2$ signed additions\strut} \\
        AMR counter & 1 & \parbox[c]{5cm}{\centering\strut $4N$ CNOT gates, $N$ controlled increments of $g$\strut} & \parbox[c]{5cm}{\centering\strut $4N$ CNOT gates, $N$ controlled increments of $g$\strut} \\
        Pair coins or pair selection & $L$ & \parbox[c]{5cm}{\centering\strut $J$ $R_Y$ and $J$ $H$ gates\strut} & \parbox[c]{5cm}{\centering\strut $U_J$ on $\lceil\log_2J\rceil$ qubits, 1 $H$ gate\strut} \\
        Pair-difference shift & $L$ & \parbox[c]{5cm}{\centering\strut $d^2S_N$ signed additions, $4dS_N$ CNOT gates\strut} & \parbox[c]{5cm}{\centering\strut $d^2(N-1)$ signed additions, $4d(N-1)$ CNOT gates, $2S_N$ label-controlled $X$ gates\strut} \\
        Isotropic shift & $L$ & \parbox[c]{5cm}{\centering\strut $d$ $R_Y$ and $d$ $H$ gates, $d$ signed additions\strut} & \parbox[c]{5cm}{\centering\strut $d$ $R_Y$ and $d$ $H$ gates, $d$ signed additions\strut} \\
        \bottomrule
    \end{tabular}
    \caption{A summary of the most significant operation costs for each subcircuit of the pair sum and single random pair circuits (Figs.~\ref{fig:pair-sum-circuit} and~\ref{fig:single_pair_circuit}), with the registers of Table~\ref{tbl:qubit-costs}. A signed addition on a register of width $w$ has cost $\leq w(w+1)$ multi-controlled $X$ gates; a controlled increment similarly has cost $w$ multi-controlled $X$ gates. Here $w=b$ for $P$ and $w=\lceil\log_2(N+1)\rceil$ for the AMR counter. For pair-difference shifts, $S_N=\sum_{a<b}(b-a)=N(N^2-1)/6$ moves. When AMR is enabled, each signed addition is replaced by $\leq N + 1$ signed additions over each AMR group label $g$.}
    \label{tbl:subcircuit-costs}
\end{table*}

\begin{table*}[p]
    \centering
    \begin{adjustbox}{max width=\textwidth}
    \begin{tabular}{c | c | c | c}
  \hline
  Method & Qubits & Main circuit operations & Shots or queries \\
  \hline
  SWAP test \cite{Buhrman2001}
    & $\max(n_h+3,2n_h+1)$
    & \parbox[c]{5cm}{\centering\strut One controlled SWAP after loading\strut}
    & $O(\epsilon^{-2})$ shots \\
  Hadamard test \cite{Luongo2024}
    & $2n_h+1$
    & \parbox[c]{5cm}{\centering\strut Two Hadamards and controlled state preparation\strut}
    & $O(\epsilon^{-2})$ shots \\
  Amplitude estimation \cite{Brassard2002}
    & $2n_h+n_\phi+1$
    & \parbox[c]{5cm}{\centering\strut Controlled Grover iterations\strut}
    & $O(\epsilon^{-1})$ oracle queries \\
  Covariance matrix preparation \cite{Gordon2022}
    & $\max(n_h+n_d,2n_h+1)$
    & \parbox[c]{5cm}{\centering\strut Prepare the centered history state\strut}
    & $O(\epsilon^{-2})$ shots per readout \\
  \hline
\end{tabular}

    \end{adjustbox}
    \caption{Costs of the existing quantum methods described in Appendix~\ref{sec:appendix-comparison-methods} against which we compare our methods. Here, $\epsilon$ is the additive precision of each estimated quantity, $n_h=\lceil\log_2 N\rceil$ is the number of qubits used to index $N$ histories, $n_d=\lceil\log_2 d\rceil$ is the number of qubits used to label each parameter, and $n_\phi$ is the number of phase qubits used for amplitude estimation. The qubits column counts the widest measurement circuit for each method. Shot or query counts are per estimated quantity.}
    \label{tbl:covariance_qualgorithms}
\end{table*}

\clearpage

\section{\label{sec:results} Results}

In this section, we summarize results from various simulations performed of our methods and the existing methods listed in Table~\ref{tbl:covariance_qualgorithms}. Our implementation is publicly available on GitHub in the Quovar repository~\cite{quovar}.

\begin{figure}[hbp]
    \centering
    \includegraphics[width=\linewidth]{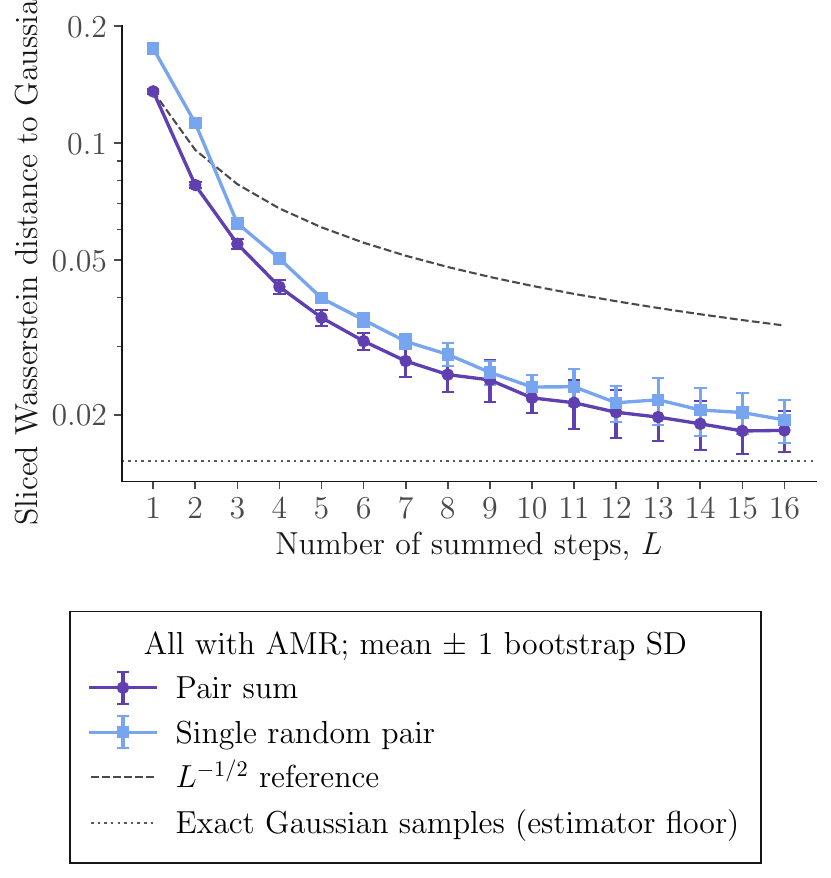}
    \caption{Convergence of the pair sum and single random pair random walks to the desired Gaussian walk on a noiseless simulator. The vertical axis uses the sliced Wasserstein distance, defined in Equation~\eqref{eq:swd}. The $L^{-1/2}$ reference is anchored to the value for pair sum at $L = 1$. \textit{Setup:} We simulate a walk over $d=2$ parameters beginning with $N=3$ history vectors constructed from tilted step basis vectors. The isotropic step is set to $\nu=0.1$. Both methods use AMR, refining a 256-cell local mesh spanning 0.08 units per parameter, with $9+\lceil\log_2 L\rceil$ qubits per parameter. We sample $10^5$ circuit shots per point. We compute the distances using 48 projection directions over 48 bootstrap resamples of 8,192 shots.}
    \label{fig:clt_convergence}
\end{figure}

In Figure~\ref{fig:clt_convergence}, we show the convergence of our covariance-scaled step distribution to a Gaussian. We compare the convergence rate with an $L^{-1/2}$ reference curve, as predicted by Berry--Esseen-type bounds under the assumption of finite third moment \cite{Durrett1991}.
To quantify the distance from the desired Gaussian distribution, we use the sliced Wasserstein distance. Let $z_{i,j}$ denote the $j$-th smallest of the $n$ summed steps, normalized so that the steps have unit-covariance and projected onto the $i$-th of $M$ directions, and let $\Phi$ denote the standard-Gaussian CDF. Then, the sliced Wasserstein-1 distance is
\begin{align}
    \operatorname{SWD}_1 = \dfrac{1}{M n} \sum_{i=1}^M \sum_{j=1}^n \abs{z_{i,j} - \Phi^{-1}\left(\frac{j-1/2}{n}\right)},
    \label{eq:swd}
\end{align}
interpreted as averaging the distance from the sample CDF to the exact Gaussian CDF along each projected parameter direction. The exact references are obtained using a classical algorithm.

\begin{figure*}[tp]
    \centering
    \includegraphics[width=\linewidth]{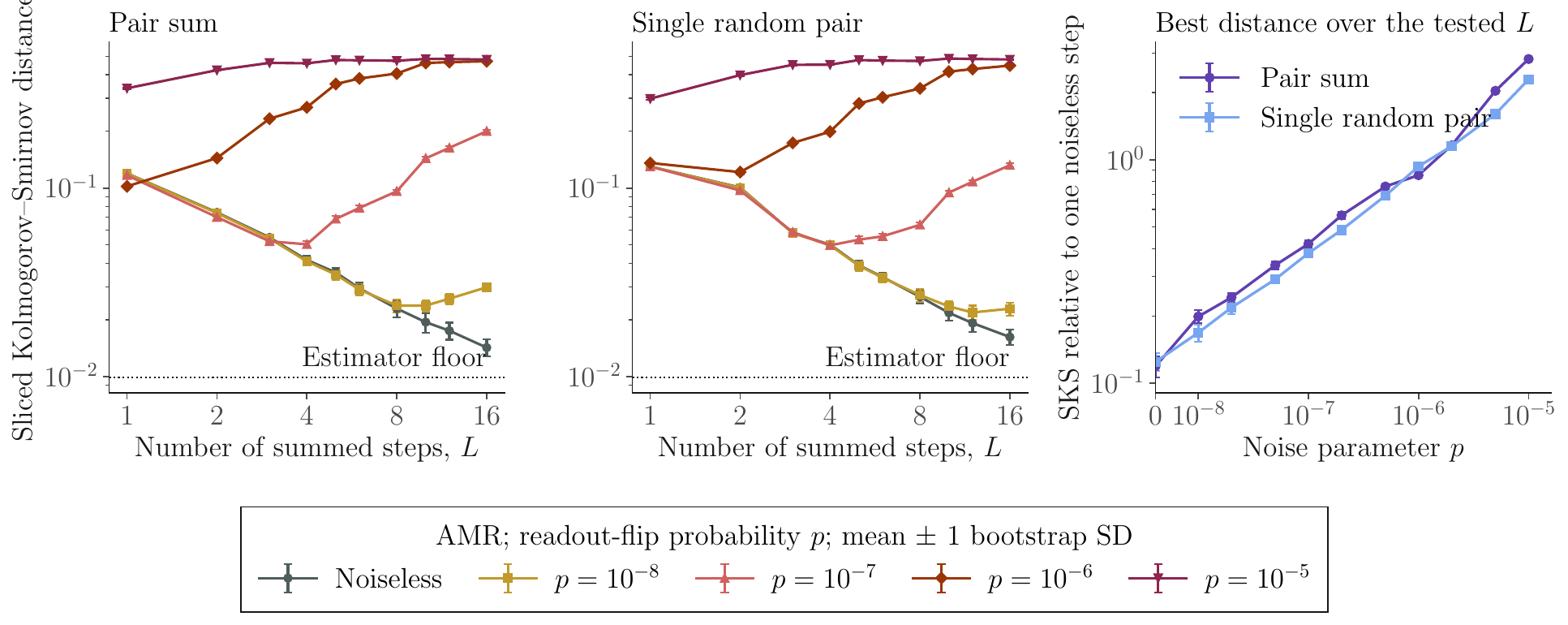}
    \caption{Gaussian-shape convergence of the fixed-history step sums under the approximate instruction-block noise model. The vertical axis uses sliced Kolmogorov--Smirnov distance. The dotted line is the Gaussian sampling floor. After a number of summed steps, our methods diverge from the noiseless case. \textit{Setup:} The setup for this figure is as in Figure~\ref{fig:clt_convergence}.}
    \label{fig:clt_convergence_noisy}
\end{figure*}

In Figure~\ref{fig:clt_convergence_noisy}, we test the convergence of our proposed methods on noisy simulators. First, we fix a hardware-native noise parameter $p$. Then, for an instruction $\U$ which compiles down to $n$ hardware-native gates acting on a set $Q$ of $\abs{Q} = m$ qubits, we set the gate failure probability to be $p_\mathrm{fail} \defeq 1-(1-p)^n$ and define a depolarizing noise channel as
\begin{align}
    \mathcal{E}_{\U}(\rho) = (1-p_\mathrm{fail}) \U \rho \U^\dagger + p_\mathrm{fail} \tr[Q]{\U \rho \U^\dagger} \dfrac{\I}{2^m}.
    \label{eq:block-depolarizing}
\end{align}
That is, each operation has probability $p_\mathrm{fail}$ of replacing the target qubit state with the maximally-mixed state.
Additionally, we fix a readout failure probability $p_\mathrm{readout} = p$ such that
\begin{align}
    \P[x_\mathrm{measured} = x_\mathrm{true}] &= 1 - p_\mathrm{readout},
    \label{eq:readout-flip}
\end{align}
where $x$ denotes a single qubit state; that is, each qubit is flipped with probability $p$ upon readout.

For this figure, we note that the Wasserstein distance tends to blow up rapidly for slightly noisy datasets, making it hard to resolve differences in data at different noise strengths. This motivates a switch from the Wasserstein distance to the Kolmogorov--Smirnov statistic. For the $i$-th of $M$ directions, we compare the empirical CDF of the normalized projections $z_{i,j}$ with the standard-Gaussian CDF as
\begin{align}
    F_{n,i}(x) &\defeq \frac{1}{n}\sum_{j=1}^n \Ind[z_{i,j} \leq x], \\
    F_i^\ast(x) &\defeq \Phi(x),
\end{align}
where $\Ind[A]$ is the indicator random variable on the event $A$.
Then, we define the sliced Kolmogorov--Smirnov statistic as
\begin{align}
    \operatorname{SKS} \defeq \frac{1}{M}\sum_{i=1}^M \sup_{x\in\mathbb{R}} \abs{F_{n,i}(x) - \Phi(x)},
\end{align}
interpreted as the average of the largest CDF discrepancy from a standard Gaussian.
The step count which minimizes this distance depends on noise strength, with stronger noise favoring fewer summed substeps; this CDF distance does not bound covariance error from rare, large displacements.

\begin{figure*}[t]
    \centering
    \includegraphics[width=.8\linewidth]{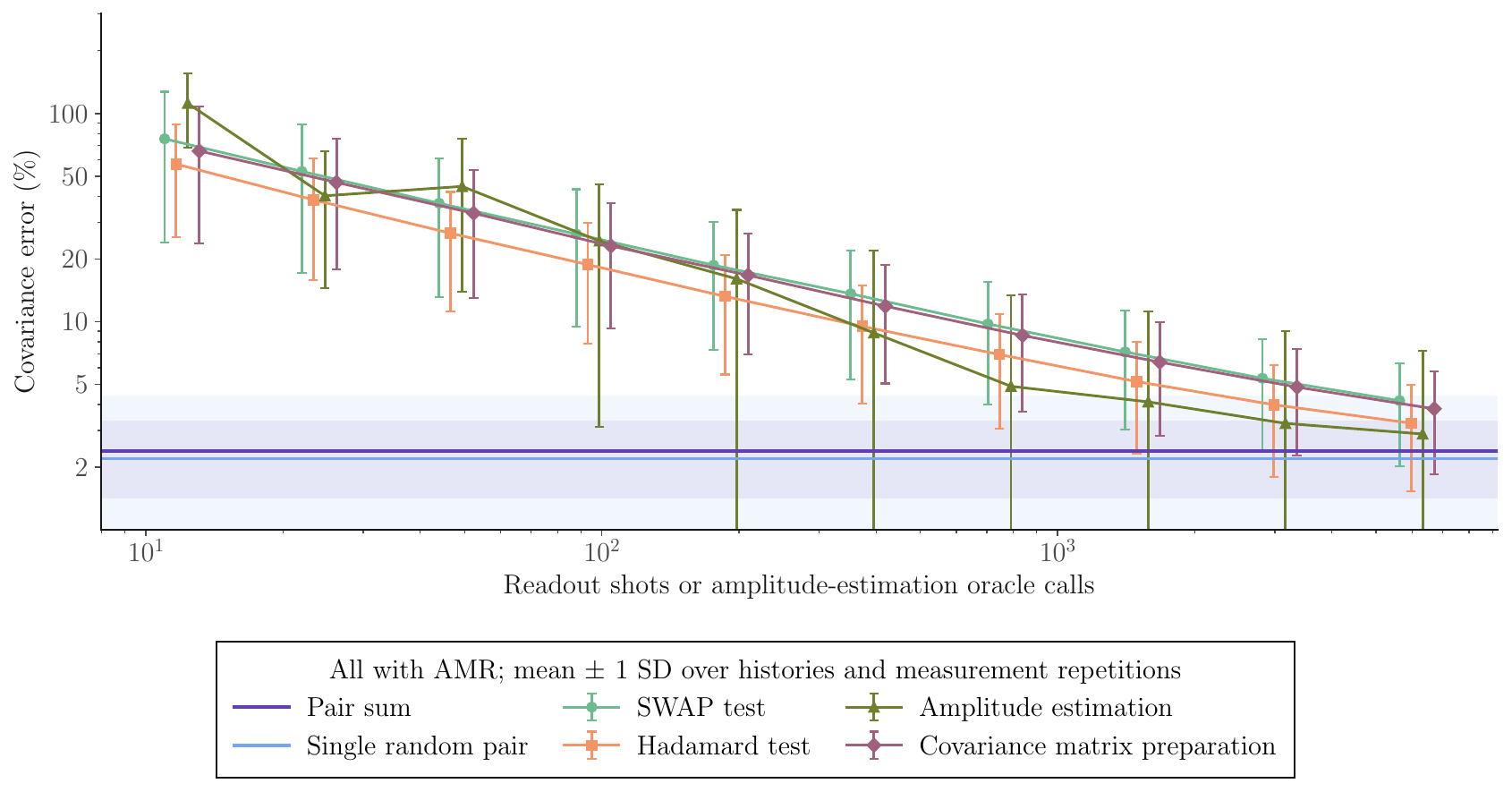}
    \caption{Comparison of covariance errors for our direct methods (horizontal lines) against readout-based or oracle-based methods. For our methods, there is no intermediate readout or oracle call, so the error is constant and primarily due to mesh rounding and the finite-mesh isotropic term; while the other methods also face those limitations, they have finite-readout estimation error which decreases with the measurement or query budget. \textit{Setup:} We simulate a walk over $d=2$ parameters beginning with $N=3$ history vectors constructed from tilted step basis vectors. Measurement-based methods use up to 6,144 shots and 100 measurement repetitions per history.}
    \label{fig:step_generation}
\end{figure*}

In Figure~\ref{fig:step_generation}, we plot the covariance error of the next step generated by each method against the quantity of classical or hybrid resources used by each method.
We define covariance error by the relative Frobenius error against $\gamma^2\widehat\Sigma_N$ of the continuous history in physical units, so it includes the finite-mesh isotropic term.  Our direct methods do not require intermediate classical resources, so their covariance errors are independent of the horizontal axis, while the classical-resource-based methods gradually converge over hundreds of readout shots or oracle calls.

\begin{figure*}[tp]
    \centering
    \includegraphics[width=.8\linewidth]{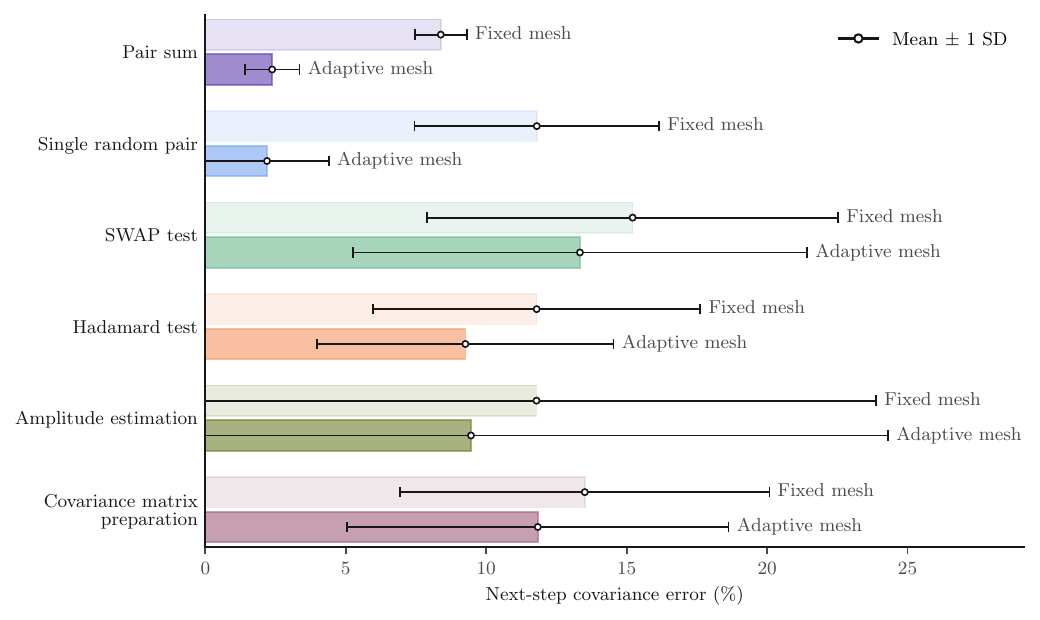}
    \caption{Comparison of covariance method errors with and without AMR. \textit{Setup:} The setup for this figure is as in Figure~\ref{fig:step_generation}, with a budget of up to 384 shots and 50 measurement repetitions per history. The fixed mesh uses 8 qubits, providing 256 cells spanning approximately 0.08 units per parameter. The AMR runs refine the mesh using 9 qubits per parameter.}
    \label{fig:covariance_methods}
\end{figure*}

In Figure~\ref{fig:covariance_methods}, we compare the performance of the various covariance methods with a fixed local mesh and with AMR. While the readout baselines also improve by smaller relative amounts at this budget, the new methods introduced in this work reduce in error by factors of approximately 3.5 and 5.4 for pair sum and single random pair, respectively, showing an improvement for this tested geometry and these register widths. This plot evaluates all 64 history branches of one fixed data geometry, which we next vary across seven test cases.

\begin{figure*}
    \centering
    \includegraphics[width=.8\linewidth]{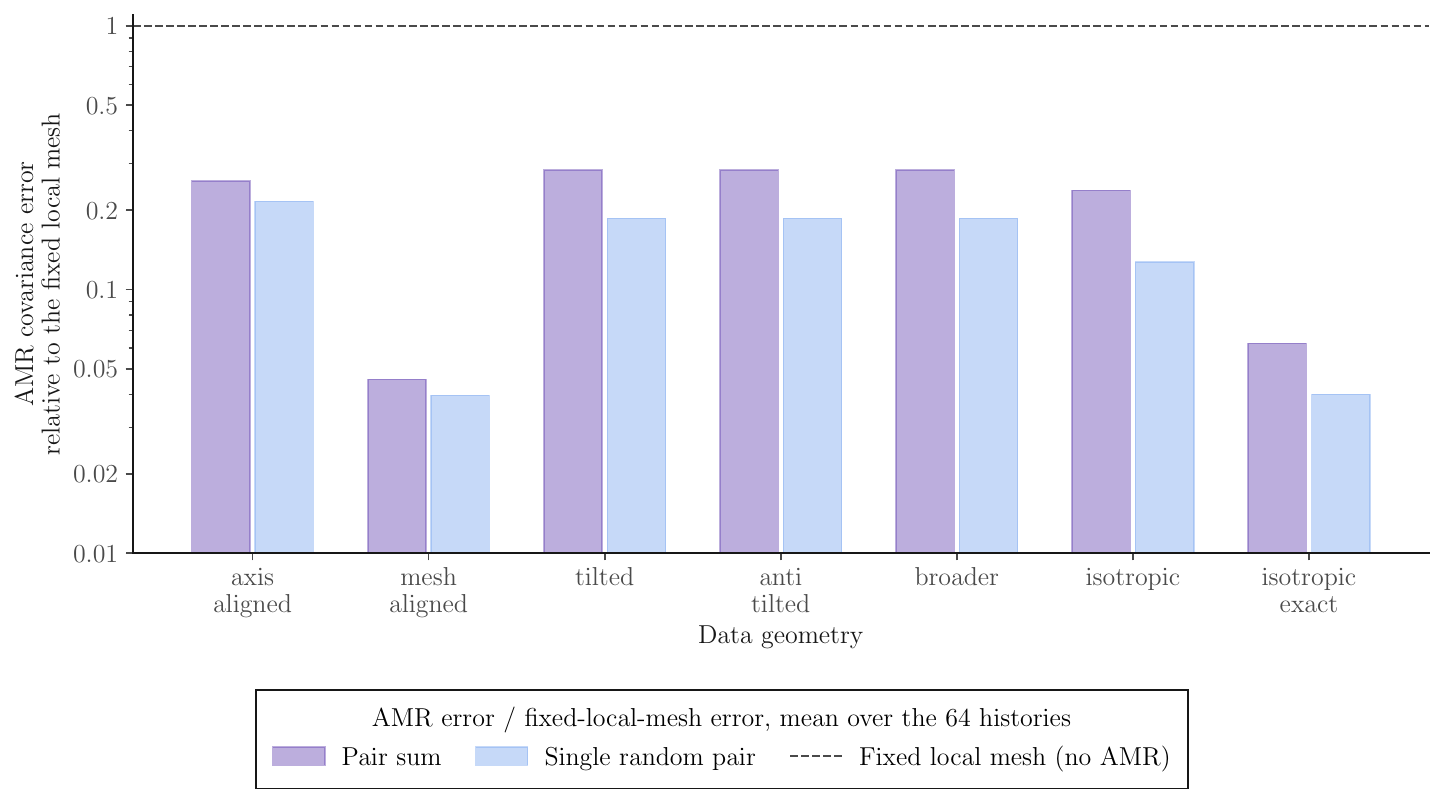}
    \caption{Ratio of next-step covariance error with AMR relative to without AMR for pair sum and single random pair across seven geometries. \textit{Setup:} The setup for this figure is as in Figure~\ref{fig:step_generation}.}
    \label{fig:amr_covariance_error}
\end{figure*}

In Figure~\ref{fig:amr_covariance_error}, we compare the covariance error for our pair sum and single random pair methods across the different data geometries from Figure~\ref{fig:amr_data_geometries}. Both AMR-assisted methods outperform the fixed local mesh on all seven geometries. AMR helps most for the two geometries which are perfectly mesh-aligned. On the mesh-aligned and isotropic-exact geometries which already sit exactly on the fixed mesh, the post-refinement isotropic term also reduces the error significantly.

\section{\label{sec:discussion} Discussion}

In this work, we formulated two new methods for generating random walk steps whose normalized sums converge to Gaussian distributions with the desired covariance, namely the pair sum and single random pair methods. We show via simulations that these methods indeed converge on the tilted geometry and that, with AMR, their next-step covariance is accurate on all seven data geometries. AMR improves next-step covariance accuracy on the seven tested geometries by refining from register bounds set by the known step basis vectors, with some overhead. Our implementations are fully coherent, in the sense that they retain the history and step coins until final readout, whereas the selected comparison implementations measure covariance estimates before preparing a step. At the tested intermediate-readout budgets, our direct steps have smaller next-step covariance errors than the selected readout baselines when both are performed with AMR. We perform tests over different data geometries to show the broad applicability of our results. However, all methods discussed here may benefit from more application-aware fine tuning.

AMR lowered pair-sum covariance error on all seven tested geometries, including the two already represented exactly by the local mesh before adding the isotropic term. Our results prompt a deeper theoretical analysis of the design of this methodology, especially with respect to application-aware fine tuning.

Our work is also limited to noiseless and simple noise models; better algorithms may be formulated by taking a specific noise model into account. Moreover, we do not explicitly assume any sort of coupling map, so our results will likely vary depending on the coupling available on any given architecture and the cost of non-local coupling. Our algorithm also uses the full set of history states. We discuss qubit count for different size sets, but we leave convergence tests for partial history sets to future work.

Besides the primary estimators for covariance detailed in this work, we have also separately explored an estimator based on Cauchy--Schwarz upper/lower bounds, an estimator based on a zero-mean assumption (motivated by applications using zero-mean Morlet--Gabor wavelets), and a readout-based estimator which only takes minimal pair measurements; however, these estimators were very weak in performance and are thus excluded from this paper. We propose exploration of additional covariance estimation methods which admit natural maps onto quantum hardware.

One key application of this work is gravitational-wave analysis. The algorithm BayesWave \cite{cornish2015bayeswave} is an example of a reversible-jump MCMC (RJMCMC) which provided inspiration for this project. This work only covers the covariance steps and adaptive mesh, while a full quantum RJMCMC algorithm also requires an acceptance protocol and satisfaction of the reversible-jump condition for a wavelet basis. We leave this for future work.

\begin{acknowledgements}
    The authors thank Siddhant Doshi and Aryan Bavera for helpful discussions regarding MCMC methods used in gravitational-wave physics and other applications.
\end{acknowledgements}

\textit{Statement of Data Availability:}
The code used to produce the figures in this paper can be found in Reference~\cite{quovar}.

\textit{Statement of AI Usage:}
The ideas in this work, including the covariance-scaled step generation methods and the particular AMR methodology, were solely the ideas of the authors. Original code was written by the authors, but AI was used for generating code and figures, LaTeX formatting, and proofreading. The final manuscript was verified in its entirety by both authors prior to release.

\FloatBarrier

\clearpage
\onecolumngrid
\appendix

\section{Covariance-scaled step generation methods}
\label{sec:appendix-covariance}

\subsection{Pair sum method}
\label{sec:appendix-pair-sum}

We show the decomposed subcircuits for each general step of the pair sum circuit in Figure~\ref{fig:pair-sum-circuit}. Where applicable, the subcircuit is only shown for a single parameter or a single history; many of these subcircuits must be repeated for every parameter or every history step.

\begin{appendixfigure}
    \centering
    \adjustbox{max width=\columnwidth}{\ifcsname qvStyleLoaded\endcsname\expandafter \fi
\let\qvStyleLoaded\relax
\edef\qvEndLineChar{\the\endlinechar}\endlinechar=-1
\ifcsname qvFitBox\endcsname\else\newsavebox\qvFitBox\fi
\def\qvfit{\begin{lrbox}{\qvFitBox}}
\def\endqvfit{\end{lrbox}%
  \ifdim\wd\qvFitBox>\linewidth
    \sbox\qvFitBox{\resizebox{\linewidth}{!}{\usebox\qvFitBox}}\fi
  \ifdim\dimexpr\ht\qvFitBox+\dp\qvFitBox\relax>.8\textheight
    \sbox\qvFitBox{\resizebox*{!}{.8\textheight}{\usebox\qvFitBox}}\fi
  \usebox\qvFitBox}
\ifcsname tikzpicture\endcsname
\def\qvUseTikzLibrary#1{%
  \ifhmode\kern1sp\relax\fi
  \expandafter\let\csname tikz@library@#1@loaded\endcsname\relax
  \edef\qvLibraryEndLineChar{\the\endlinechar}\endlinechar=13\relax
  \usetikzlibrary{#1}%
  \endlinechar=\qvLibraryEndLineChar\relax
  \ifhmode\qvDropSpaces\fi}
\def\qvDropSpaces{%
  \ifdim\lastskip=0pt\relax
    \ifdim\lastkern=1sp\relax\unkern\fi
  \else
    \unskip\expandafter\qvDropSpaces
  \fi}
\qvUseTikzLibrary{arrows.meta}
\qvUseTikzLibrary{fit}
\qvUseTikzLibrary{backgrounds}
\definecolor{qvInk}{HTML}{171717}
\definecolor{qvBurgundy}{HTML}{8E2450}
\definecolor{qvSalmon}{HTML}{D0605E}
\definecolor{qvRust}{HTML}{9B3604}
\definecolor{qvSage}{HTML}{4F5D5C}
\definecolor{qvIndigo}{HTML}{6040B0}
\tikzset{
  qv diagram/.style={font=\fontsize{11}{13}\selectfont},
  qv init/.style={draw=qvInk,fill=qvSage!42,rounded corners=0pt},
  qv hist/.style={draw=qvInk,fill=qvSalmon!42,rounded corners=0pt},
  qv coin/.style={draw=qvInk,fill=qvRust!42,rounded corners=0pt},
  qv pair/.style={draw=qvInk,fill=qvBurgundy!42,rounded corners=0pt},
  qv iso/.style={draw=qvInk,fill=qvSage!42,rounded corners=0pt},
  qv readout/.style={draw=qvInk,fill=qvRust!42,rounded corners=0pt},
  qv quantum amr/.style={draw=qvInk,fill=qvIndigo!42,rounded corners=0pt},
  qv optional/.style={draw=qvInk!55,dashed,rounded corners=2pt,inner xsep=3pt,inner ysep=4pt},
  qv optional label/.style={font=\itshape\small,text=qvInk},
  qv scale/.style={draw=qvInk,fill=qvBurgundy!42,rounded corners=0pt},
  qv definition/.style={minimum width=15mm},
  qv equals/.style={draw=none,fill=none,minimum width=3mm,inner sep=0pt},
}
\fi
\endlinechar=\qvEndLineChar\relax
\begin{qvfit}
\begin{quantikz}[qv diagram,row sep=.45cm,column sep=.6cm]
\lstick{$\lvert0\rangle^{\otimes b}$}
  & \gate[style={qv init,qv definition}]{U_{\mathrm{init}}^{(j)}}
  & \qw
  & \gate[style={qv equals}]{=}\setwiretype{n}
  & {}
  & \gate[style={qv init}]{\displaystyle\bigotimes_{t=0}^{b-1}X^{b_{j,t}}}\setwiretype{q}
  & \rstick{$\lvert p_j\rangle$}\qw
\end{quantikz}
\end{qvfit}%
}
    \caption{The initialization subcircuit acts on an initial state $\ket{0}^{\otimes b}$ to prepare the initial vector $\xi_j^{(0)}$ for parameter $j$. It uses the binary representation $b_j$ and applies an $X$ gate when $b_{j,t}=1$ and does nothing otherwise, resulting in the vector $\ket{p_j}$.}
    \label{fig:subcircuit-initialization}
\end{appendixfigure}

\begin{appendixfigure}
    \centering
    \adjustbox{max width=\columnwidth}{%
\begin{qvfit}
\begin{quantikz}[qv diagram,row sep=.6cm,column sep=.6cm]
\lstick{$\lvert p\rangle_P$}
  & \gate[wires=2,style={qv hist,qv definition}]{U_{\mathrm{hist}}^{(i,\ell)}}
  & \qw
  & \gate[wires=2,style={qv equals}]{=}\setwiretype{n}
  & {}
  & \setwiretype{q}
  & \gate[style={qv hist}]{+\bm{m}_\ell}
  & \gate[style={qv hist}]{-2\bm{m}_\ell} & \qw \\
\lstick{$\lvert c_{i,\ell}\rangle$}
  & \qw & \qw & \setwiretype{n} & {}
  & \setwiretype{q}\qw
  & \qw & \ctrl{-1} & \qw
\end{quantikz}
\end{qvfit}%
}
    \caption{The history preparation subcircuit builds the history vectors given in Equation~\eqref{eq:history-from-coins}. To reconstruct the history at step $i$, it reconstructs the history using rounded basis vectors $\bm{m}_\ell$ by always adding $\bm{m}_\ell$ and subtracting $2\bm{m}_\ell$ only when the coin qubit is in the state $\ket{1}$. This adds $\bm{m}_\ell$ for $c_{i,\ell}=+1$ and subtracts it for $c_{i,\ell}=-1$. Repeating over all steps and basis vectors gives the history in mesh cells. With AMR, the additions are controlled by the counter.}
    \label{fig:subcircuit-history-preparation}
\end{appendixfigure}

\begin{appendixfigure}
    \centering
    \adjustbox{max width=\columnwidth}{%
\begin{qvfit}
\begin{quantikz}[qv diagram,row sep=.6cm,column sep=.65cm]
\lstick{$\lvert0\rangle_{u_{ab}}$}
  & \gate[wires=2,style={qv coin,qv definition}]{U_{\mathrm{coin}}^{(a,b)}}
  & \qw
  & \gate[wires=2,style={qv equals}]{=}\setwiretype{n}
  & {}
  & \gate[style={qv coin}]{R_y(\theta_q)}\setwiretype{q}
  & \qw \\
\lstick{$\lvert0\rangle_{s_{ab}}$}
  & \qw & \qw & \setwiretype{n} & {}
  & \gate[style={qv coin}]{H}\setwiretype{q} & \qw
\end{quantikz}
\end{qvfit}%
}
    \caption{The pair coins subcircuit constructs a lazy coin for an unordered pair $(a,b)$ of differences. The rotation by $\theta_q=2\arcsin\sqrt q$ sets the move qubit $u_{ab}$ with probability $q$, and the Hadamard gate makes the sign qubit $s_{ab}$ a fair coin. The pair contributes $R_{ab}=+1$ or $-1$ when $u_{ab}$ is in the $\ket{1}$ state and zero otherwise. Each pair uses new coins at each substep.}
    \label{fig:subcircuit-pair-coins}
\end{appendixfigure}

\begin{appendixfigure}
    \centering
    \adjustbox{max width=\columnwidth}{%
\begin{qvfit}
\begin{quantikz}[qv diagram,row sep=.55cm,column sep=.45cm]
\lstick{$\lvert p\rangle_P$}
  & \gate[wires=5,style={qv pair,qv definition}]{U_{\mathrm{pair}}^{(a,b;i,\ell)}}
  & \qw
  & \gate[wires=5,style={qv equals}]{=}\setwiretype{n}
  & {}
  & \setwiretype{q}
  & \qw & \gate[style={qv pair}]{-\bm{m}_\ell}
  & \gate[style={qv pair}]{+2\bm{m}_\ell} & \qw & \qw & \qw \\
\lstick{$\lvert c_{i,\ell}\rangle$}
  & \qw & \qw & \setwiretype{n} & {}
  & \ctrl{3}\setwiretype{q}
  & \qw & \qw & \qw & \qw & \ctrl{3} & \qw \\
\lstick{$\lvert u_{ab}\rangle$}
  & \qw & \qw & \setwiretype{n} & {}
  & \setwiretype{q}
  & \qw & \ctrl{-2} & \ctrl{-2} & \qw & \qw & \qw \\
\lstick{$\lvert s_{ab}\rangle$}
  & \qw & \qw & \setwiretype{n} & {}
  & \setwiretype{q}
  & \ctrl{1} & \qw & \qw & \ctrl{1} & \qw & \qw \\
\lstick{$\lvert0\rangle_a$}
  & \qw & \qw & \setwiretype{n} & {}
  & \targ{}\setwiretype{q}
  & \targ{} & \qw & \ctrl{-4} & \targ{} & \targ{}
  & \rstick{$\lvert0\rangle_a$}\qw
\end{quantikz}
\end{qvfit}%
}
    \caption{The history pair shift subcircuit adds the signed difference for pair $(a,b)$ in Equation~\eqref{eq:pair-sum-step} using Equation~\eqref{eq:history-difference-from-coins} for each step $a < i \leq b$. If the pair's move qubit is set, the work qubit combines the history sign and the pair sign to choose the direction, and the adders add $-R_{ab}c_{i,\ell}\bm{m}_\ell$. Repeating over every step from $a+1$ to $b$ and every basis vector adds $R_{ab}(\bm\xi_g^{(a)}-\bm\xi_g^{(b)})$, where the subscript marks the history rounded on the mesh corresponding to group $g$. With AMR, the additions are controlled by the counter as in Figure~\ref{fig:subcircuit-counter-controlled-shift}.}
    \label{fig:subcircuit-history-pair-shift}
\end{appendixfigure}

\begin{appendixfigure}
    \centering
    \adjustbox{max width=\columnwidth}{%
\begin{qvfit}
\begin{quantikz}[qv diagram,row sep=.6cm,column sep=.6cm]
\lstick{$\lvert p_j\rangle$}
  & \gate[wires=3,style={qv iso,qv definition}]{U_{\mathrm{iso}}^{(j)}}
  & \qw
  & \gate[wires=3,style={qv equals}]{=}\setwiretype{n}
  & {}
  & \setwiretype{q}
  & \gate[style={qv iso}]{+1} & \gate[style={qv iso}]{-2} & \qw \\
\lstick{$\lvert0\rangle_{u_j}$}
  & \qw & \qw & \setwiretype{n} & {}
  & \gate[style={qv iso}]{R_y(\theta_\nu)}\setwiretype{q}
  & \ctrl{-1} & \ctrl{-1} & \qw \\
\lstick{$\lvert0\rangle_{s_{\mathrm{iso},j}}$}
  & \qw & \qw & \setwiretype{n} & {}
  & \gate[style={qv iso}]{H}\setwiretype{q}
  & \qw & \ctrl{-2} & \qw
\end{quantikz}
\end{qvfit}%
}
    \caption{The isotropic shift subcircuit adds the isotropic shift $\bm\iota$ along parameter $j$. The rotation by $\theta_\nu=2\arcsin\sqrt\nu$ sets the move qubit $u_j$ with probability $\nu$, and the Hadamard gate makes the sign a fair coin, so the shift is $\pm 1$ cell with probability $\nu/2$ each. Repeating the circuit over all $d$ parameters adds covariance $\nu I_d$ in units of mesh cells, as in Eq.~\eqref{eq:pair-sum-covariance}.}
    \label{fig:subcircuit-isotropic-shift}
\end{appendixfigure}

\FloatBarrier

\subsection{Single random pair method}
\label{sec:appendix-single-pair}

We show the decomposed subcircuits for each general step of the single random pair circuit in Figure~\ref{fig:single_pair_circuit}. The circuit for the single random pair method is similar to that for the pair sum method; only the subcircuits unique to this method are shown here. As explained for pair sum, where applicable, the subcircuit is only shown for a single parameter or a single history.

\begin{appendixfigure}
    \centering
\begin{qvfit}
\begin{quantikz}[qv diagram,row sep=.6cm,column sep=.6cm]
\lstick{$\lvert0\rangle^{\otimes(n-1)}_{I_0,\dots,I_{n-2}}$}
  & \gate[wires=2,style={qv coin,qv definition}]{U_J}
  & \qw
  & \gate[wires=2,style={qv equals}]{=}\setwiretype{n}
  & {}
  & \setwiretype{q}\qw & \gate[style={qv coin}]{H^{\otimes(n-1)}} & \gate[style={qv coin}]{U_{J-2^{n-1}}} & \qw \\
\lstick{$\lvert0\rangle_{I_{n-1}}$}
  & \qw & \qw & \setwiretype{n} & {}
  & \gate[style={qv coin}]{R_y(\theta_J)}\setwiretype{q} & \octrl{-1} & \ctrl{-1} & \qw
\end{quantikz}
\end{qvfit}%

    \caption{The pair selection subcircuit selects one of the $J=\binom{N}{2}$ unordered pairs with probability $1/J$ each for Equation~\eqref{eq:single-pair-step}, using a label register of $n=\lceil\log_2 J\rceil$ qubits. The rotation by $\theta_J=2\arcsin\sqrt{(J-2^{n-1})/J}$ sets the top label qubit $I_{n-1}$ with probability $(J-2^{n-1})/J$. If $I_{n-1}$ is not set, the Hadamard gates select one of the first $2^{n-1}$ labels uniformly; otherwise, $U_{J-2^{n-1}}$, built in the same way, selects one of the remaining $J-2^{n-1}$ labels. For $N=3$, $J=3$, so $\theta_J=2\arcsin\sqrt{1/3}$ and $U_1$ is the identity. Each substep uses a new pair label.}
    \label{fig:subcircuit-pair-selection}
\end{appendixfigure}

\begin{appendixfigure}
    \centering
\begin{qvfit}
\begin{quantikz}[qv diagram,row sep=.5cm,column sep=.38cm]
\lstick{$\lvert I_0\rangle$}
  & \gate[wires=7,style={qv pair,qv definition}]{U_{\mathrm{shift}}^{(i,\ell)}}
  & \qw
  & \gate[wires=7,style={qv equals}]{=}\setwiretype{n}
  & {}
  & \octrl{1}\setwiretype{q} & \ctrl{1} & \qw & \qw & \qw & \qw & \qw & \qw & \octrl{1} & \ctrl{1} & \qw \\
\lstick{$\lvert I_1\rangle$}
  & \qw & \qw & \setwiretype{n} & {}
  & \octrl{1}\setwiretype{q} & \octrl{1} & \qw & \qw & \qw & \qw & \qw & \qw & \octrl{1} & \octrl{1} & \qw \\
\lstick{$\lvert0\rangle_f$}
  & \qw & \qw & \setwiretype{n} & {}
  & \targ{}\setwiretype{q} & \targ{} & \qw & \qw & \ctrl{4} & \ctrl{3} & \qw & \qw & \targ{} & \targ{}
  & \rstick{$\lvert0\rangle_f$}\qw \\
\lstick{$\lvert c_{i,\ell}\rangle$}
  & \qw & \qw & \setwiretype{n} & {}
  & \setwiretype{q}\qw & \qw & \ctrl{2} & \qw & \qw & \qw & \qw & \ctrl{2} & \qw & \qw & \qw \\
\lstick{$\lvert s\rangle$}
  & \qw & \qw & \setwiretype{n} & {}
  & \setwiretype{q}\qw & \qw & \qw & \ctrl{1} & \qw & \qw & \ctrl{1} & \qw & \qw & \qw & \qw \\
\lstick{$\lvert0\rangle_a$}
  & \qw & \qw & \setwiretype{n} & {}
  & \setwiretype{q}\qw & \qw & \targ{} & \targ{} & \qw & \ctrl{1} & \targ{} & \targ{} & \qw & \qw
  & \rstick{$\lvert0\rangle_a$}\qw \\
\lstick{$\lvert p\rangle_P$}
  & \qw & \qw & \setwiretype{n} & {}
  & \setwiretype{q}\qw & \qw & \qw & \qw & \gate[style={qv pair}]{-\widetilde{\bm{m}}_\ell}
  & \gate[style={qv pair}]{+2\widetilde{\bm{m}}_\ell} & \qw & \qw & \qw & \qw & \qw
\end{quantikz}
\end{qvfit}%

    \caption{The selected pair shift subcircuit adds the scaled difference $R(\widetilde{\bm\xi}^{(a)}-\widetilde{\bm\xi}^{(b)})$ in Equation~\eqref{eq:single-pair-step} for the pair selected in Figure~\ref{fig:subcircuit-pair-selection}, using the rescaled basis vectors $\widetilde{\bm{m}}_\ell$. The work qubit combines the history sign and the pair sign $s$ to choose the direction, and the adders controlled on $f$ add $-R\,c_{i,\ell}\widetilde{\bm{m}}_\ell$. Repeating over every step and basis vector adds the selected difference. With AMR, the additions are controlled by the counter as in Figure~\ref{fig:subcircuit-counter-controlled-shift}.}
    \label{fig:subcircuit-select-pair-shift}
\end{appendixfigure}


\section{\label{sec:appendix-amr} Adaptive mesh refinement}

We show the decomposed subsircuits for each general step of the AMR process described in Section~\ref{sec:amr}.
\begin{appendixfigure}
    \centering
    \adjustbox{max width=\columnwidth}{%
\begin{qvfit}
\begin{quantikz}[qv diagram,row sep=.5cm,column sep=.65cm]
\lstick{$\lvert p_0\rangle$}
  & \gate[wires=4,style={qv pair,qv definition}]{U_{\mathrm{inc}}^{(3)}}
  & \qw
  & \gate[wires=4,style={qv equals}]{=}\setwiretype{n}
  & {}
  & \ctrl{2}\setwiretype{q} & \ctrl{1} & \targ{} & \qw \\
\lstick{$\lvert p_1\rangle$}
  & \qw & \qw & \setwiretype{n} & {}
  & \ctrl{1}\setwiretype{q} & \targ{} & \qw & \qw \\
\lstick{$\lvert p_2\rangle$}
  & \qw & \qw & \setwiretype{n} & {}
  & \targ{}\setwiretype{q} & \qw & \qw & \qw \\
\lstick{$\lvert u\rangle$}
  & \qw & \qw & \setwiretype{n} & {}
  & \ctrl{-1}\setwiretype{q} & \ctrl{-2} & \ctrl{-3} & \qw
\end{quantikz}
\end{qvfit}%
}
    \caption{The controlled increment subcircuit increments the register $\ket{p_0p_1p_2}$, with least significant qubit $p_0$, when the control qubit $u$ is in the $\ket{1}$ state. Each multi-controlled $X$ gate flips $p_t$ when $u$ and every lower qubit $p_0,\dots,p_{t-1}$ are in the $\ket{1}$ state, starting from the most significant qubit. Repeating the pattern on more qubits increments any register, as for the counter $g$ in Figure~\ref{fig:subcircuit-quantum-amr-counter}.}
    \label{fig:subcircuit-controlled-increment}
\end{appendixfigure}

\begin{appendixfigure}
    \centering
    \adjustbox{max width=\columnwidth}{%
\begin{qvfit}
\begin{quantikz}[qv diagram,row sep=.55cm,column sep=.5cm]
\lstick{$\lvert c_{i,1}\rangle$}
  & \gate[wires=4,style={qv quantum amr,qv definition}]{U_{\mathrm{count}}^{(i)}}
  & \qw
  & \gate[wires=4,style={qv equals}]{=}\setwiretype{n}
  & {}
  & \ctrl{2}\setwiretype{q} & \qw & \qw & \qw & \ctrl{2} & \qw \\
\lstick{$\lvert c_{i,2}\rangle$}
  & \qw & \qw & \setwiretype{n} & {}
  & \setwiretype{q} & \ctrl{1} & \qw & \ctrl{1} & \qw & \qw \\
\lstick{$\lvert0\rangle_a$}
  & \qw & \qw & \setwiretype{n} & {}
  & \targ{}\setwiretype{q} & \targ{} & \ctrl{1} & \targ{} & \targ{}
  & \rstick{$\lvert0\rangle_a$}\qw \\
\lstick{$\lvert g\rangle$}
  & \qw & \qw & \setwiretype{n} & {}
  & \setwiretype{q} & \qw & \gate[style={qv quantum amr}]{+1} & \qw & \qw
  & \rstick{$\lvert g+\chi_i\rangle$}\qw
\end{quantikz}
\end{qvfit}%
}
    \caption{The AMR counter subcircuit computes the group label $g$. For step $i$, the two CNOT gates set the work qubit to $\chi_i=c_{i,1}\oplus c_{i,2}$, which is 1 exactly when the two signs differ, and the controlled increment of Figure~\ref{fig:subcircuit-controlled-increment} adds $\chi_i$ to the counter. The work qubit is then reset to $\ket{0}_a$. Repeating over all $N$ steps gives $g$ on $\lceil\log_2(N+1)\rceil$ qubits.}
    \label{fig:subcircuit-quantum-amr-counter}
\end{appendixfigure}

\begin{appendixfigure}
    \centering
    \adjustbox{max width=\columnwidth}{%
\begin{qvfit}
\begin{quantikz}[qv diagram,row sep=.55cm,column sep=.5cm]
\lstick{$\lvert p\rangle_P$}
  & \gate[wires=3,style={qv quantum amr,qv definition}]{+\bm{m}^{(g)}}
  & \qw
  & \gate[wires=3,style={qv equals}]{=}\setwiretype{n}
  & {}
  & \gate[style={qv quantum amr}]{+\bm{m}^{(0)}}\setwiretype{q}
  & \gate[style={qv quantum amr}]{+\bm\delta_0}
  & \gate[style={qv quantum amr}]{+\bm\delta_1}
  & \gate[style={qv quantum amr}]{+\bm\delta_{01}} & \qw \\
\lstick{$\lvert g_0\rangle$}
  & \qw & \qw & \setwiretype{n} & {}
  & \setwiretype{q} & \ctrl{-1} & \qw & \ctrl{-1} & \qw \\
\lstick{$\lvert g_1\rangle$}
  & \qw & \qw & \setwiretype{n} & {}
  & \setwiretype{q} & \qw & \ctrl{-2} & \ctrl{-1} & \qw
\end{quantikz}
\end{qvfit}%
}
    \caption{The counter-controlled shift subcircuit adds a basis vector $\bm{m}^{(g)}=\bm{m}_\ell(g)$ rounded on the mesh of group $g$, using Equation~\eqref{eq:integer-grid-modes} for pair sum or Equation~\eqref{eq:scaled-integer-grid-modes} for single random pair. It always adds $\bm{m}^{(0)}$, it adds $\bm\delta_0=\bm{m}^{(1)}-\bm{m}^{(0)}$ when $g_0$ is in the $\ket{1}$ state, it adds $\bm\delta_1=\bm{m}^{(2)}-\bm{m}^{(0)}$ when $g_1$ is in the $\ket{1}$ state, and it adds $\bm\delta_{01}=\bm{m}^{(3)}-\bm{m}^{(2)}-\bm{m}^{(1)}+\bm{m}^{(0)}$ when both are in the $\ket{1}$ state; thus, each counter value $g$ adds exactly $\bm{m}^{(g)}$. With AMR, this subcircuit replaces every adder of a basis vector in the history preparation and shift subcircuits.}
    \label{fig:subcircuit-counter-controlled-shift}
\end{appendixfigure}

\FloatBarrier

\section{Existing covariance methods}
\label{sec:appendix-comparison-methods}

There exist numerous quantum algorithms which can estimate the covariance matrix; the ones we compare against are listed in Table~\ref{tbl:covariance_qualgorithms}. These implementations estimate covariance-related quantities which must then be translated into a covariance-scaled step. All methods load the history as classical data and output covariance estimates via repeated circuit measurements. In our implementation, the measured covariance estimates are regularized by replacing negative eigenvalues with 0 such that the covariance is positive semi-definite, then the isotropic regularizer term is added, and this final sum is fed into an ideal Gaussian step loader.

\subsection{\label{sec:appendix-helpers} Helper circuits}

A few of the methods use helper circuits, summarized in this subsection.

\begin{appendixfigure}
    \centering
    \adjustbox{max width=\columnwidth}{%
\begin{qvfit}
\begin{quantikz}[qv diagram,row sep=.5cm,column sep=.55cm]
\lstick{$\lvert i_0\rangle$}
  & \gate[wires=5,style={qv pair,qv definition}]{U_v^{(1,2)}}
  & \qw
  & \gate[wires=5,style={qv equals}]{=}\setwiretype{n}
  & {}
  & \ctrl{1}\setwiretype{q} & \qw \\
\lstick{$\lvert i_1\rangle$}
  & \qw & \qw & \setwiretype{n} & {}
  & \octrl{1}\setwiretype{q} & \qw \\
\lstick{$\lvert j_0\rangle$}
  & \qw & \qw & \setwiretype{n} & {}
  & \octrl{1}\setwiretype{q} & \qw \\
\lstick{$\lvert j_1\rangle$}
  & \qw & \qw & \setwiretype{n} & {}
  & \ctrl{1}\setwiretype{q} & \qw \\
\lstick{$\lvert0\rangle_a$}
  & \qw & \qw & \setwiretype{n} & {}
  & \gate[style={qv pair}]{R_y(\theta_{12})}\setwiretype{q} & \qw
\end{quantikz}
\end{qvfit}%
}
    \caption{The value rotation subcircuit encodes the value $v_{ij}$ of a pair of history samples in the extra qubit. When the sample labels are in the state $\ket{i}\ket{j}$, the rotation sets the extra qubit to $\ket{1}$ with probability $v_{ij}$, rescaled to lie between 0 and 1; the term shown is for $(i,j)=(1,2)$. Repeating the circuit over all ordered pairs sets the extra qubit with probability given by the rescaled mean of $v_{ij}$, from which the covariance entry is recovered.}
    \label{fig:pair-product-rotation}
\end{appendixfigure}

\begin{appendixfigure}
    \centering
    \adjustbox{max width=\columnwidth}{%
\begin{qvfit}
\begin{quantikz}[qv diagram,row sep=.6cm,column sep=.55cm]
\lstick{$\lvert0\rangle_{d_0}$}
  & \gate[wires=2,style={qv hist,qv definition}]{U_{\hat x}}
  & \qw
  & \gate[wires=2,style={qv equals}]{=}\setwiretype{n}
  & {}
  & \setwiretype{q}\qw & \gate[style={qv hist}]{R_y(\theta_0)} & \gate[style={qv hist}]{R_y(\theta_1)} & \qw \\
\lstick{$\lvert0\rangle_{d_1}$}
  & \qw & \qw & \setwiretype{n} & {}
  & \gate[style={qv hist}]{R_y(\theta)}\setwiretype{q} & \octrl{-1} & \ctrl{-1} & \qw
\end{quantikz}
\end{qvfit}%
}
    \caption{The amplitude encoding subcircuit loads a normalized four-component vector, here the centered history of one parameter padded with zeros. The first rotation splits the norm between the two halves, and the controlled rotations set the components and their signs within each half. The SWAP test and covariance matrix preparation load their states in the same way.}
    \label{fig:hadamard-test-encoding}
\end{appendixfigure}

\subsection{\label{sec:appendix-swap-test} SWAP test}

A SWAP test~\cite{Buhrman2001,Lloyd2013} performed on the centered histories of two parameters measures how far apart they are. Using the variances of the two measurements gives the covariance of the parameters.

\begin{appendixfigure}
    \centering
    \adjustbox{max width=\columnwidth}{%
\begin{qvfit}
\begin{quantikz}[qv diagram,row sep={0.7cm,between origins},column sep=0.5cm]
\lstick{$\lvert0\rangle^{\otimes\lceil\log_2N\rceil}_{\mathrm{data}}$}
  & \gate[wires=2,style={qv hist}]{U_\psi} & \qw & \qw & \qw & \qw \\
\lstick{$\lvert0\rangle_{f}$}
  & & \qw & \swap{1} & \qw & \qw \\
\lstick{$\lvert0\rangle_{\phi}$}
  & \gate[style={qv hist}]{U_\phi} & \qw & \targX{} & \qw & \qw \\
\lstick{$\lvert0\rangle_{a}$}
  & \qw & \gate[style={qv coin}]{H} & \ctrl{-1} & \gate[style={qv coin}]{H} & \meter{}
\end{quantikz}
\end{qvfit}%
}
    \caption{The SWAP test circuit compares the centered histories of the two parameters, loaded as in Figure~\ref{fig:swap-test-states}. The ancilla probability amplitude is set by the ratio of the covariance relative to the total variance, determined by the variance circuits of Figure~\ref{fig:swap-test-variance}.}
    \label{fig:swap-test-circuit}
\end{appendixfigure}

\begin{appendixfigure}
    \centering
    \adjustbox{max width=\columnwidth}{%
\begin{qvfit}
\begin{quantikz}[qv diagram,row sep=.6cm,column sep=.55cm]
\lstick{$\lvert0\rangle_{\mathrm{data}}$}
  & \gate[wires=2,style={qv hist,qv definition}]{U_\psi}
  & \qw
  & \gate[wires=2,style={qv equals}]{=}\setwiretype{n}
  & {}
  & \setwiretype{q}\qw & \gate[style={qv hist}]{U_{\hat x}} & \gate[style={qv hist}]{U_{\hat y}} & \qw \\
\lstick{$\lvert0\rangle_{f}$}
  & \qw & \qw & \setwiretype{n} & {}
  & \gate[style={qv coin}]{H}\setwiretype{q} & \octrl{-1} & \ctrl{-1} & \qw \\
\lstick{$\lvert0\rangle_{\phi}$}
  & \gate[style={qv hist,qv definition}]{U_\phi}
  & \qw
  & \gate[style={qv equals}]{=}\setwiretype{n}
  & {}
  & \gate[style={qv hist}]{R_y(\theta_\phi)}\setwiretype{q} & \qw & \qw & \qw
\end{quantikz}
\end{qvfit}%
}
    \caption{The state preparation subcircuits load the two histories for the SWAP test. $U_\psi$ loads the normalized history of one of the parameters chosen by the flag qubit. The rotation gate in $U_\phi$ loads their norms based on the phase angle.}
    \label{fig:swap-test-states}
\end{appendixfigure}

\begin{appendixfigure}
    \centering
    \adjustbox{max width=\columnwidth}{%
\begin{qvfit}
\begin{quantikz}[qv diagram,row sep=.6cm,column sep=.55cm]
\lstick{$\lvert0\rangle_{i}$}
  & \gate[wires=3,style={qv scale,qv definition}]{U_{\mathrm{var}}^{(k)}}
  & \qw
  & \gate[wires=3,style={qv equals}]{=}\setwiretype{n}
  & {}
  & \gate[style={qv coin}]{U_N}\setwiretype{q} & \gate[wires=3,style={qv pair}]{U_{v}} & \qw \\
\lstick{$\lvert0\rangle_{j}$}
  & \qw & \qw & \setwiretype{n} & {}
  & \gate[style={qv coin}]{U_N}\setwiretype{q} & & \qw \\
\lstick{$\lvert0\rangle_{a}$}
  & \qw & \qw & \setwiretype{n} & {}
  & \setwiretype{q}\qw & & \qw
\end{quantikz}
\end{qvfit}%
}
    \caption{The variance circuit uses the pair-product circuit of Section~\ref{sec:appendix-helpers} to compute the squared differences of one parameter between every pair of history samples. For each parameter, its extra qubit probability amplitude is proportional to that parameter's variance.}
    \label{fig:swap-test-variance}
\end{appendixfigure}

\FloatBarrier

\subsection{\label{sec:appendix-hadamard-test} Hadamard test}

A Hadamard test~\cite{Luongo2024} measures the overlap of the two normalized, centered parameter histories, which gives their correlation. Multiplying by the two measured standard deviations using the variance subcircuits of Figure~\ref{fig:swap-test-variance} finally gives their covariance.

\begin{appendixfigure}
    \centering
    \adjustbox{max width=\columnwidth}{%
\begin{qvfit}
\begin{quantikz}[qv diagram,row sep={0.7cm,between origins},column sep=0.5cm]
\lstick{$\lvert0\rangle^{\otimes\lceil\log_2N\rceil}_{\mathrm{data}}$}
  & \qw & \gate[style={qv hist}]{U_{\hat x}} & \gate[style={qv hist}]{U_{\hat y}} & \qw & \qw \\
\lstick{$\lvert0\rangle_{a}$}
  & \gate[style={qv coin}]{H} & \octrl{-1} & \ctrl{-1} & \gate[style={qv coin}]{H} & \meter{}
\end{quantikz}
\end{qvfit}%
}
    \caption{The Hadamard test circuit loads the normalized histories of the two parameters using the amplitude encoding helper circuit, controlled on the ancilla. The ancilla then reads 0 with a probability set by their correlation.}
    \label{fig:hadamard-test-circuit}
\end{appendixfigure}

\FloatBarrier

\subsection{\label{sec:appendix-amplitude-estimation} Amplitude estimation}

The amplitude estimation method writes each covariance entry as a rescaled mean of products of pair differences and uses standard amplitude estimation~\cite{Brassard2002} to measure the corresponding probability encoded by the pair-product subcircuit $U_{\mathrm{cov}}^{(kl)}$.

\begin{appendixfigure}
    \centering
    \adjustbox{max width=\columnwidth}{%
\begin{qvfit}
\begin{quantikz}[qv diagram,row sep={0.65cm,between origins},column sep=0.45cm]
\lstick{$\lvert0\rangle_{\phi_0}$}
  & \gate[style={qv coin}]{H} & \ctrl{4} & \qw & \qw & \gate[wires=4,style={qv readout}]{\mathrm{QFT}^\dagger} & \meter{} \\
\lstick{$\lvert0\rangle_{\phi_1}$}
  & \gate[style={qv coin}]{H} & \qw & \ctrl{3} & \qw & & \meter{} \\
\lstick{$\vdots$} \setwiretype{n}
  & & & & & & \\
\lstick{$\lvert0\rangle_{\phi_{n_\phi-1}}$}
  & \gate[style={qv coin}]{H}\setwiretype{q} & \qw & \qw & \ctrl{1} & & \meter{} \\
\lstick{$\lvert0\rangle^{\otimes(2\lceil\log_2N\rceil+1)}$}
  & \gate[style={qv pair}]{U_{\mathrm{cov}}^{(kl)}} & \gate[style={qv pair}]{Q} & \gate[style={qv pair}]{Q^{2}}
  & \gate[style={qv pair}]{Q^{2^{n_\phi-1}}} & \qw & \qw
\end{quantikz}
\end{qvfit}%
}
    \caption{The amplitude estimation circuit measures the probability that the pair-product circuit $U_{\mathrm{cov}}^{(kl)}$ sets in the extra qubit, with one circuit for each covariance entry. Each phase qubit controls a power of the Grover operator $Q$ from Figure~\ref{fig:amplitude-estimation-grover}, and the inverse quantum Fourier transform turns the phase into an estimate of that probability.}
    \label{fig:amplitude-estimation-circuit}
\end{appendixfigure}

\begin{appendixfigure}
    \centering
    \adjustbox{max width=\columnwidth}{%
\begin{qvfit}
\begin{quantikz}[qv diagram,row sep=.65cm,column sep=.5cm]
\lstick{$\lvert\cdot\rangle_{ij}$}
  & \gate[wires=2,style={qv pair,qv definition}]{Q}
  & \qw
  & \gate[wires=2,style={qv equals}]{=}\setwiretype{n}
  & {}
  & \setwiretype{q}\qw & \gate[wires=2,style={qv pair}]{U_{\mathrm{cov}}^{(kl)\dagger}} & \gate[wires=2,style={qv coin}]{S_0}
  & \gate[wires=2,style={qv pair}]{U_{\mathrm{cov}}^{(kl)}} & \qw \\
\lstick{$\lvert\cdot\rangle_{a}$}
  & \qw & \qw & \setwiretype{n} & {}
  & \gate[style={qv coin}]{Z}\setwiretype{q} & & & & \qw
\end{quantikz}
\end{qvfit}%
}
    \caption{The Grover operator of amplitude estimation. $Z$ marks the states in which the extra qubit is $\ket{1}$, and each application rotates the state by an angle set by the measured probability.}
    \label{fig:amplitude-estimation-grover}
\end{appendixfigure}

\FloatBarrier

\subsection{Covariance matrix preparation}
\label{sec:appendix-covariance-preparation}

The covariance matrix preparation method~\cite{Gordon2022} prepares an ensemble-average density matrix corresponding to the covariance matrix. The cited work prepares the covariance via classical random sampling, but we avoid this and instead load the history as amplitudes of the parameter and history registers.

\begin{appendixfigure}
    \centering
    \adjustbox{max width=\columnwidth}{%
\begin{qvfit}
\begin{quantikz}[qv diagram,row sep={0.7cm,between origins},column sep=0.5cm]
\lstick{$\lvert0\rangle_{\mathrm{parameter}}$}
  & \gate[wires=2,style={qv hist}]{U_X} & \gate[style={qv coin}]{H^{b}} & \meter{} & \setwiretype{c}\rstick{$\widetilde\rho$} \\
\lstick{$\lvert0\rangle^{\otimes\lceil\log_2N\rceil}_{\mathrm{history}}$}
  & & \qw & \qw & \rstick{traced out}
\end{quantikz}
\end{qvfit}%
}
    \caption{The covariance matrix preparation circuit loads the centered history as probability amplitudes such that the parameter qubit holds the covariance matrix normalized by its trace. Measuring it in the $Z$ basis ($b=0$) gives the diagonal entries, while measuring it in the $X$ basis ($b=1$) gives the off-diagonal entry.}
    \label{fig:covariance-preparation-circuit}
\end{appendixfigure}

\begin{appendixfigure}
    \centering
    \adjustbox{max width=\columnwidth}{%
\begin{qvfit}
\begin{quantikz}[qv diagram,row sep=.6cm,column sep=.55cm]
\lstick{$\lvert0\rangle_{i}$}
  & \gate[wires=3,style={qv scale,qv definition}]{U_{\mathrm{tr}}}
  & \qw
  & \gate[wires=3,style={qv equals}]{=}\setwiretype{n}
  & {}
  & \gate[style={qv coin}]{U_N}\setwiretype{q} & \gate[wires=3,style={qv pair}]{U_{v}} & \qw \\
\lstick{$\lvert0\rangle_{j}$}
  & \qw & \qw & \setwiretype{n} & {}
  & \gate[style={qv coin}]{U_N}\setwiretype{q} & & \qw \\
\lstick{$\lvert0\rangle_{a}$}
  & \qw & \qw & \setwiretype{n} & {}
  & \setwiretype{q}\qw & & \qw
\end{quantikz}
\end{qvfit}%
}
    \caption{The trace circuit uses the pair-product helper circuit to compute the squared distances between every pair of history samples. Its extra qubit uses the trace of the sample covariance to set the scale for covariance matrix preparation.}
    \label{fig:covariance-preparation-trace}
\end{appendixfigure}

\FloatBarrier

\clearpage

\twocolumngrid

\bibliographystyle{apsrev4-2}
\bibliography{references}

\end{document}